\documentclass[11pt,a4paper]{article}
\usepackage[dvipsnames]{xcolor}
\usepackage{jheppub}
\usepackage{changes}
\usepackage{amsthm}
\usepackage{epstopdf}
\usepackage{multirow}
\usepackage{braket}
\usepackage{tabularx}
\usepackage{tcolorbox}
\usepackage{marvosym}
\usepackage{todonotes}
\usepackage{array}
\usepackage{slashed}
\usepackage{cancel}
\usepackage[active]{srcltx}
\usepackage{tikz}
\usepackage{overpic}
\usepackage{dsfont}

\usetikzlibrary{calc,arrows.meta,decorations.pathmorphing,decorations.markings}
\tikzset{
  wline/.style={double distance=2pt, line width=0.4pt},
  gluon/.style={decorate,
    decoration={coil, aspect=0.7, amplitude=3pt, segment length=5pt}},
  vtx/.style={circle, fill=black, inner sep=1.6pt},
  quark/.style={decoration={markings,
      mark=at position 0.58 with {\arrow{Stealth[length=5pt]}}},
    postaction={decorate}},
  cut/.style={dashed, dash pattern=on 4pt off 3pt, line width=0.5pt},
}

\newcommand{\p}{\partial}
\newcommand{\s}[1]{\slashed{#1}}
\newcommand{\m}[1]{\mathbf{#1}}

\newcommand{\f}[1]{\mathcal{#1}}

\newcommand{\ms}{\overline{\text{MS}}}
\newcommand{\unit}{\mathds{1}}

\newcounter{RSQ}

\allowdisplaybreaks

\title{One-loop leading-twist matching kernel for quasi and pseudo gluon GPDs for arbitrary Lorentz indices}

\preprint{TUM-HEP-1624/26\qquad\today}

\author[a,b]{Yao Ji,}
\author[c]{Jakob Schönleber,}
\author[d,e,f]{Raza Sabbir Sufian}
\author[g]{and Sergey Syritsyn}

\affiliation[a]{School of Science and Engineering, The Chinese University of Hong Kong, Shenzhen 518172, China}
\affiliation[b]{South China Center for Theoretical Particle and Nuclear Physics, NSFC,
  Southern Center for Nuclear-Science Theory (SCNT),
  Institute of Modern Physics, Chinese Academy of Sciences, Huizhou 516000, China}
\affiliation[c]{Physik Department T31, James-Franck-Straße 1, Technische Universität München,
  D-85748 Garching, Germany}
\affiliation[d]{Department of Physics, New Mexico State University,
  Las Cruces, New Mexico 88003, USA}
\affiliation[e]{RIKEN-BNL Research Center, Brookhaven National Laboratory,
  Upton, New York 11973, USA}
\affiliation[f]{Physics Department, Brookhaven National Laboratory,
  Upton, New York 11973, USA}
\affiliation[g]{Department of Physics and Astronomy, Stony Brook University,
  Stony Brook, New York 11794, USA}

\abstract{We present a  one-loop calculation of the perturbative matching kernels for off-forward gluon matrix elements with all Lorentz indices kept open, providing a crucial step toward first-principles determinations of gluon generalized parton distributions (GPDs) in lattice QCD. We compute the next-to-leading-order matching kernels connecting quasi and pseudo distributions to their leading-twist light-cone counterparts in both momentum and coordinate space. Our calculation extends previous off-forward results restricted to specific index combinations and forward calculations involving all indices, enabling the systematic construction of projections onto gluon GPDs with potentially reduced higher-twist contamination. In the forward limit, our results agree with the recent calculation of Monahan and Neumann and confirm a finite discrepancy with the coordinate-space matching kernels of Balitsky, Morris, and Radyushkin. We also recover the independent off-forward results of Yao, Ji, and Zhang for their specific gluon operator. Our results establish a general perturbative matching framework for lattice QCD calculations of gluon GPDs, advancing the study of the three-dimensional gluonic structure and mechanical properties of hadrons.}

\begin{document}
\maketitle

\section{Introduction}

A central challenge in Quantum Chromodynamics (QCD) and modern nuclear physics is understanding the gluonic structure of hadrons, in particular of the pion, the pseudo-Goldstone boson of spontaneously broken chiral symmetry, and the gluonic origins of nucleon spin and mass. Nucleons account for nearly all the mass of visible matter in the universe. In the absence of first-principles results, limited experimental constraints, and the difficulty of isolating individual gluon generalized parton distributions (GPDs)~\cite{Muller:1994ses,Ji:1996ek,Radyushkin:1997ki} experimentally, lattice QCD determinations of unpolarized, polarized, and transversity gluon GPDs will enable the construction of impact-parameter-dependent gluon distributions~\cite{Burkardt:2000za,  Ralston:2001xs, Diehl:2002he}. These distributions will reveal how gluons contribute to hadron mass and nucleon spin and uncover the three-dimensional structure (tomography) of hadrons~\cite{Accardi:2012qut}. Gluon GPDs are also essential for understanding hadrons' mechanical properties, including pressure and shear forces~\cite{Polyakov:2002yz, Polyakov:2018zvc}, and for interpreting deeply virtual Compton scattering and deeply virtual meson production; see the recent review~\cite{Guo:2026swz} on these topics.

In order to facilitate the calculation of gluon GPDs in lattice QCD, in Ref.~\cite{Schoenleber:2024auy}, we presented a method to achieve a Lorentz-covariant parametrization of the off-forward gluon matrix elements for both spin-$0$ and spin-$1/2$ hadrons in terms of  a linearly independent basis of tensor structures, which is crucial for projecting and separating lattice QCD (LQCD) matrix elements into light-cone distributions. We determined the appropriate projections of the LQCD matrix elements onto the corresponding generalized Ioffe-time distributions~\cite{Braun:1994jq,Radyushkin:2019owq} at the leading power, which in the light-cone limit can be separately projected onto all eight gluon GPDs. As the next step, we present the calculation of the next-to-leading-order (NLO) matching kernel for matching the off-forward hadronic matrix elements onto the leading-twist light-cone distributions both in momentum space~\cite{Ji:2014gla} and in coordinate space~\cite{Braun:1994jq,Radyushkin:2019owq,Radyushkin:2017cyf,Ma:2017pxb}, in order to carry out gluon-GPD calculations in the quasi-PDF~\cite{Ji:2013dva,Ji:2014gla,Ji:2020ect} and pseudo-PDF~\cite{Radyushkin:2017cyf,Orginos:2017kos} frameworks (see Refs.~\cite{Cichy:2018mum,Constantinou:2020hdm} for reviews of lattice approaches). One-loop matching kernels for quasi- and pseudo-distributions have been computed for quark and gluon PDFs and for quark GPDs in Refs.~\cite{Xiong:2013bka,Ji:2015qla,Wang:2017qyg,Izubuchi:2018srq,Radyushkin:2018cvn,Zhang:2018ggy,Liu:2019urm,Wang:2019tgg,Balitsky:2019krf}. In comparison to the previous study~\cite{Yao:2022vtp} co-authored by one of the authors of the present manuscript, we keep all indices open, which is particularly nontrivial for the gluon operator. This is a necessary investigation in comparison to the matching kernel obtained for specific indices in~\cite{Yao:2022vtp}, since a wide variety of projections can match onto the leading-twist light-cone distributions, and it is not a priori clear which one is the best, i.e., least contaminated by subleading-twist contributions~\cite{Balitsky:2019krf,Balitsky:2021cwr}, as has also been seen numerically in LQCD calculations~\cite{HadStruc:2022yaw, Khan:2022vot, Good:2024iur} for forward gluon matrix elements. Since those projections are complicated linear combinations of different components, it is necessary to know the matching kernel for all components, in particular for off-forward matrix elements. The results will also reveal the structure of their UV divergences, which is relevant for  proper renormalization of their linear combinations.

Our matching calculation is general for off-forward kinematics and arbitrary indices. Its forward limit can be compared with the recent one-loop calculation of unpolarized gluon matrix elements in the $\overline{\mathrm{MS}}$ scheme of Ref.~\cite{Monahan:2026skv}. We confirm that result and, in particular, the discrepancy between the coordinate-space matching kernels of~\cite{Monahan:2026skv} and~\cite{Balitsky:2019krf,Balitsky:2021qsr}, which is characterized by a finite polynomial common to all index combinations. Our calculation is also in agreement with the calculation for the specific gluon operator in Ref.~\cite{Yao:2022vtp}. In summary, our work provides one-loop matching of off-forward gluon matrix elements for all index combinations, generalizing the off-forward calculation for a specific set of indices~\cite{Yao:2022vtp} and the forward results of Ref.~\cite{Monahan:2026skv}.

\section{Review and definitions} \label{sec: review}

We consider the bilocal QCD operators:
\begin{align}
\m Q^{(\Gamma)}(z_1,z_2) &= \bar q_i(z_1) [z_1,z_2]_{\rm fun} \Gamma_{ij} q_j(z_2),
\\
\m G^{\mu \nu \alpha \beta}(z_1,z_2) &= F^{\mu \nu A}(z_1) [z_1,z_2]_{\rm adj}^{AB} F^{\alpha \beta B}(z_2),
\end{align}
where $q$ is a quark field of a given flavor (the flavor index is generally left implicit throughout), $F^{\mu \nu A}$ is the gluon field strength tensor and $[z_1,z_2]_R$ denotes the straight Wilson line for the fundamental and adjoint representations $R = {\rm fun},{\rm adj}$ respectively. $\Gamma$ is a Dirac structure to be specified later. All fields are considered bare unless otherwise stated.

The structure of UV singularities of the operators $\m Q$ and $\m G$  depends on the value of $z_{12} \equiv z_1 - z_2$. Firstly, for $z_{12}^2 \neq 0$ there are linear and logarithmic UV singularities. While the linear UV divergences due to the space-like (or time-like) Wilson line are relevant for lattice calculations, they do not appear in dimensional regularization. In dimensional regularization, the renormalization factor of a bilocal operator is the product of those of its local components when the Wilson line is identified with a pair of heavy quark fields positioned at the locations of the light fields, see e.g. \cite{Ji:2015jwa,Ji:2017oey,Braun:2020ymy} for details. Hence, the renormalization factor of $\m Q^{(\Gamma)}$ is the square of the renormalization factor of the local heavy-to-light quark current and does not depend on the structure $\Gamma$. The renormalization of the local gluon-to-heavy-quark operator components of $\m G$ depends on whether its Lorentz indices are projected along or perpendicular to the Wilson line direction.

Consider for now space-like separations $z_{12}^2 < 0$. Taking the Wilson line along the $3$ direction $z_{12\mu} = (0,0,0,\sqrt{-z_{12}^2})_{\mu}$, gives (no summation over repeated indices in the following equation)
\begin{align}
\m Q^{(\Gamma)}(z_1,z_2) &= Z_Q^2(\mu) [\m Q^{(\Gamma)}]_{\ms}(z_1,z_2;\mu),\label{eq:Q-renormalization}
\\
\m G^{\mu \nu \alpha \beta} (z_1,z_2) &= Z_G^{(\mu \nu)}(\mu) Z_G^{(\alpha \beta)}(\mu) [\m G^{\mu \nu \alpha \beta}]_{\ms}(z_1,z_2;\mu),\label{eq:G-renormalization}
\end{align}
where $[...]_{\ms}$ denotes dimensional regularization with $\ms$ renormalization of both the fields and the operators. The one-loop expressions are
\begin{align} \label{eq: ZQ}
Z_Q &= 1 + \frac{\alpha_s}{4\pi \epsilon} \frac{3C_F}{2} + \f O(\alpha_s^2)
\end{align}
and for $n,m = 0,1,2$,
\begin{align} \label{eq: ZG3}
Z_G^{(3n)} &= Z_G^{(n3)} = 1 + \frac{\alpha_s}{4\pi \epsilon} \frac{\beta_0}{2} + \f O(\alpha_s^2),
\\ \label{eq: ZG0}
Z_G^{(nm)} &= Z_G^{(mn)} = 1 + \frac{\alpha_s}{4\pi \epsilon} \left ( \frac{\beta_0}{2} - C_A \right ) + \f O(\alpha_s^2),
\end{align}
where $\beta_0 = \frac{11}{3} C_A - \frac{4}{3} T_F n_f$. In fact $Z_Q$ is known through three loops and $Z_G$ is known through two loops \cite{Braun:2020ymy}.

In the case where $z_{12}^2 = 0$ the nature of UV singularities changes, so that the quark and gluon operators mix among each other and with themselves along the light-cone segment
\begin{align}
z_{12}^{\alpha} \equiv z_1 \bar \alpha + z_2 \alpha, \qquad 0 \leq \alpha \leq 1,
\end{align}
where $\bar \alpha = 1-\alpha$. Light-ray operators are most rigorously defined in terms of local leading-twist operators~\cite{Balitsky:1987bk}
\begin{align} \label{eq: localQ}
Q^{(\Gamma)}_{\mu_1 ... \mu_k; \nu_1 ... \nu_j}(x) &= {\rm LT} \, \bar q(x) \overleftarrow D_{\mu_1} ... \overleftarrow D_{\mu_k} \Gamma \overrightarrow D_{\nu_1} ... \overrightarrow D_{\nu_j} q(x)
\\ \label{eq: localG}
G_{\mu_1 ... \mu_k; \nu_1 ... \nu_j}^{\mu \nu \alpha \beta}(x) &= {\rm LT} \,  F^{\mu \nu}(x) \overleftarrow D_{\mu_1} ... \overleftarrow D_{\mu_k} \overrightarrow D_{\nu_1} ... \overrightarrow D_{\nu_j} F^{\alpha \beta}(x),
\end{align}
where LT denotes the standard leading-twist projection of the Lorentz indices, including symmetrization and trace subtraction\footnote{For the quark operators, this includes the implicit Lorentz index of $\Gamma$. For the gluon operator only one of the indices of each field strength is included in the symmetrization and trace subtraction.}. We define the generating functions of the local LT operators for generic $z_1$ and $z_2$ as
\begin{align}
\f Q^{(\Gamma)}(z_1,z_2) &= \sum_{k,j = 0}^{\infty} \frac{1}{k!j!} z_1^{\mu_1} ... z_1^{\mu_k} z_2^{\nu_1} ... z_2^{\nu_j} Q^{(\Gamma)}_{\mu_1 ... \mu_k ;\nu_1 ... \nu_j}(0),
\\
\f G^{\mu \nu \alpha \beta}(z_1,z_2) &= \sum_{k,j = 0}^{\infty} \frac{1}{k!j!} z_1^{\mu_1} ... z_1^{\mu_k} z_2^{\nu_1} ... z_2^{\nu_j}G_{\mu_1 ... \mu_k; \nu_1 ... \nu_j}^{\mu \nu \alpha \beta}(0).
\end{align}
Similarly, we define by $[\f Q]_{\ms}$ and $[\f G]_{\ms}$ the generating functions of the renormalized local operators $[Q]_{\ms}$ and $[G]_{\ms}$. In particular, evaluating $\f Q$ and $\f G$ on the light-cone $z_1^{\mu} \propto z_2^{\mu} \propto n^{\mu}$, with $n^2 = 0$, gives the light-ray operators, whose hadronic matrix elements define the parton densities. For the leading-twist light-ray operators it suffices to consider $\Gamma \in \{ \s n, \s n \gamma_5, \s n \gamma_{\perp}^{\rho} \}$. The renormalization of the light-ray operators takes the following form
\begin{align} \notag
\begin{pmatrix}
\f Q_X(u_1n,u_2n) \\ \f G_X(u_1n,u_2n)
\end{pmatrix}
&= \int_0^1 d\alpha \int_0^{\bar \alpha} d\beta\, \begin{pmatrix}
Z_{QQ}^X(\alpha,\beta;\mu) & iu_{12} Z_{QG}^X(\alpha,\beta;\mu) \\ \frac{i}{u_{12}} Z_{GQ}^X(\alpha,\beta;\mu) & Z_{GG}^X(\alpha,\beta;\mu)
\end{pmatrix}
\\ \label{eq: lightray renorm}
&\quad \times \begin{pmatrix}
[\f Q_X]_{\ms}(u_{12}^{\alpha}n,u_{21}^{\beta}n;\mu) \\ [\f G_X]_{\ms}(u_{12}^{\alpha}n,u_{21}^{\beta}n;\mu)
\end{pmatrix},
\end{align}
where $X \in \{ V, A, T\}$ and
\begin{align} \label{eq: fQV}
\f Q_V(u_1n,u_2n) &= \frac{1}{2} \sum_{\rm flavor} \left [ \f Q^{(\s n)}(u_1n,u_2n) - \f Q^{(\s n)}(u_2n,u_1n) \right ],
\\
\f Q_A(u_1n,u_2n) &= \frac{1}{2} \sum_{\rm flavor} \left [ \f Q^{(\s n \gamma_5)}(u_1n,u_2n) + \f Q^{(\s n \gamma_5)}(u_2n,u_1n) \right ],
\\
\f Q_T^{\rho}(u_1n,u_2n) &= \frac{1}{2} \sum_{\rm flavor} \left [ \f Q^{(\s n \gamma_{\perp}^{\rho})}(u_1n,u_2n) - \f Q^{(\s n \gamma_{\perp}^{\rho})}(u_2n,u_1n) \right ]
\\
\f G_V(u_1n,u_2n) &= n_{\mu} n_{\alpha} g_{\perp \nu \beta} \f G^{\mu \nu \alpha \beta}(u_1n,u_2n)
\\
\f G_A(u_1n,u_2n) &= n_{\mu} n_{\alpha} i\epsilon_{\perp \nu \beta} \f G^{\mu \nu \alpha \beta}(u_1n,u_2n)
\\
\f G_T^{\rho \sigma}(u_1n,u_2n) &= n_{\mu} n_{\alpha} \tau_{\perp \nu \beta}^{\rho \sigma} \f G^{\mu \nu \alpha \beta}(u_1n,u_2n),
\end{align}
where, using a conjugate light-cone vector $\bar n_{\mu} = (1,0,0,-1)_{\mu}$, we have defined
\begin{align}
g_{\perp}^{\mu \nu} &= g^{\mu \nu} - n^{\mu} \bar n^{\nu} - n^{\nu} \bar n^{\mu}
\\
\epsilon_{\perp}^{\mu \nu} &= \epsilon^{\mu \nu \rho \sigma} n_{\rho} \bar n_{\sigma}
\\
\tau_{\perp}^{\mu \nu \rho \sigma} &= \frac{1}{2} (g_{\perp}^{\mu \rho} g_{\perp}^{\nu \sigma} + g_{\perp}^{\mu \sigma} g_{\perp}^{\nu \rho}) - \frac{1}{2} g_{\perp}^{\mu \nu} g_{\perp}^{\rho \sigma}. \label{eq:tau}
\end{align}
The one-loop renormalization kernels are well known~\cite{Balitsky:1987bk,Belitsky:2005qn}; for completeness we provide them in our notation in Appendix~\ref{app: Zs}.

Short-distance factorization~\cite{Braun:2007wv,Ma:2014jla,Radyushkin:2017cyf,Ma:2017pxb,Izubuchi:2018srq} lets us relate the space-like separated operators $[\m Q]_{\ms}$, $[\m G]_{\ms}$ to the light-ray operators $[\f Q]_{\ms}$, $[\f G]_{\ms}$ in terms of perturbative matching kernels. For a brief schematic derivation of how short-distance factorization arises, consider the operator product expansion of $\m Q$ with a space-like vector $v^{\mu}$ with $v^2 < 0$. Then, focusing for example only on quark operators and $\Gamma = \gamma^{\mu}$, we have
\begin{align} \notag
[\m Q^{(\gamma^\mu)}]_{\ms}(u_1v,u_2v;\mu)
&= c_{\unit,Q}^{\mu}(u_{12}v;\mu)\, \unit
\\ \notag
&+ \sum_{k,j=0}^{\infty}\frac{1}{k!\,j!}
\sum_{a=0}^{k}\sum_{b=0}^{j}
\binom{k}{a}\binom{j}{b}
u_{12}^{a+b}\,
u_2^{k+j-a-b}\,
c_{ab}^{\mu\nu}(L(\mu),\alpha_s(\mu))
\\ \label{eq: OPE}
&\times
v^{\mu_1}\cdots v^{\mu_{k+j}}
[Q^{(\gamma_\nu)}_{\mu_1\ldots\mu_k;\,\mu_{k+1}\ldots\mu_{k+j}}]_{\ms}(0;\mu)
+\cdots .
\end{align}
where the last $\cdots$ denotes other operators, namely higher-twist operators and also other twist-two operators, including the gluon operators $G$ that mix with the $Q$ operators under RG evolution. The first term is the contribution of the unit operator $\unit$, which is the operator of lowest dimension in the OPE. Its coefficient function $c_{\unit,Q}^{\mu}$ is the vacuum expectation value of the space-like operator in perturbation theory. The unit operator has no anomalous dimension and does not mix with the twist-two operators, so that it plays no role in the derivation of the matching kernels. Moreover, its matrix element $\bra{p'} \unit \ket{p} = \braket{p' | p}$ vanishes for off-forward kinematics. We therefore drop it in the following. It contributes only to forward matrix elements, where it is removed by the subtraction of the vacuum expectation value; this is discussed in Appendix~\ref{app: unit}. Note that eq. \eqref{eq: OPE} looks different from the usual OPE which expands only one of the fields around the position of the other field. In this case, we have expanded both fields around the origin, which implies that the coefficients of the local operator are now polynomials in $u_1$ and $u_2$ instead of monomials $u_1^k u_2^j$. It can be checked that in the case $u_2 = 0$, the usual form of the OPE is recovered with $\frac{ u_1^{k+j}c_{kj}^{\mu \nu} }{k!j!}$ being the coefficient of $[Q^{(\gamma_\nu)}_{\mu_1\ldots\mu_k;\,\nu_1\ldots\nu_j}]_{\ms}(0)$. We have also defined the short-distance logarithm
\begin{align}
L =  \ln \frac{4 e^{-2\gamma_E}}{-\mu^2 u_{12}^2 v^2}.
\end{align}
We then have the following identity
\begin{align}
[\m Q^{(\gamma^{\mu})}]_{\ms}(u_1v,u_2v;\mu) = \int_0^1 d\alpha \, \int_0^{\bar \alpha} d\beta \, C^{\mu \nu}(\alpha ,\beta ; L, \alpha_s) [\f Q^{(\gamma_\nu)}]_{\ms}(u_{12}^{\alpha}v , u_{21}^{\beta}v ;\mu) + \cdots \, ,\label{eq:Q-nl-matching}
\end{align}
where the distribution $C^{\mu \nu}(\alpha ,\beta; L, \alpha_s(\mu))$ is related to the local coefficients as follows
\begin{align}
c_{ab}^{\mu\nu}(L, \alpha_s)
=
\int_0^1 d\alpha \int_0^{\bar\alpha} d\beta\,
C^{\mu\nu}(\alpha,\beta;L, \alpha_s)\,\bar \alpha^a\beta^b.
\end{align}
From now on, we drop the $\alpha_s(\mu)$ in the matching kernels for notational simplicity. It should be clear that $C$, and the pseudo- and quasi- matching kernels $P,W$ to be introduced later, depend on $\mu$ through the logarithms $L$ as well as through their dependence on the running coupling $\alpha_s(\mu)$. Note that this form of the convolution integral is valid only to one-loop accuracy; starting at two loops, contributions with $z_{12}^{\alpha} \leftrightarrow z_{21}^{\beta}$ in eq.~\eqref{eq:Q-nl-matching} appear. We will disregard this minor issue. Taking into account the complete set of leading-twist operators, the short-distance factorization theorem reads (with open Lorentz indices and their various contractions suppressed from notation)
\begin{align} \notag
\begin{pmatrix}
[\m Q]_{\ms}(u_1v,u_2v;\mu) \\ [\m G]_{\ms}(u_1v,u_2v;\mu)
\end{pmatrix}
&= \int_0^1 d\alpha \int_0^{\bar \alpha} d\beta\, \begin{pmatrix}
C_{QQ}(\alpha,\beta; L) & iu_{12} C_{QG}(\alpha,\beta;L ) \\ \frac{i}{u_{12}} C_{GQ}(\alpha,\beta;L) & C_{GG}(\alpha,\beta;L )
\end{pmatrix}
\\ \label{eq: factorization 1}
&\quad \times \begin{pmatrix}
[\f Q]_{\ms}(u_{12}^{\alpha}v,u_{21}^{\beta}v;\mu) \\ [\f G]_{\ms}(u_{12}^{\alpha}v,u_{21}^{\beta}v;\mu)
\end{pmatrix} + \text{twist}\geq 3.
\end{align}
The remainder includes operators of twist three or larger. For the longitudinal leading-twist projections, say $v_{\mu} \m Q^{(\gamma^{\mu})}$ and $v_{\mu} v_{\alpha} g_{\nu \beta} \m G^{\mu \nu \alpha \beta}$, the higher-twist contributions will start at twist four and are of $\f O(u_{12}^2)$ (relative to the leading-twist projection). For generic open indices, this is not the case, and we will comment on this later. In any case, it is a necessary condition that $|u_{12}| \ll\Lambda_{\rm QCD}^{-1}$ for the short-distance expansion to be meaningful.

For parton densities one considers matrix elements where all external momenta $p_j$ are highly boosted such that $n \cdot p_j \gg \Lambda_{\rm QCD}$, where $n^{\mu}$ is now a light-like vector that is implicitly related to the external kinematics and frame. Consider a corresponding auxiliary light-like vector $\bar n^{\mu}$ such that a generic vector $p^{\mu}$ can be decomposed as
\begin{align}
p^{\mu} = n \cdot p \, \bar n^{\mu} + \bar n \cdot p \, n^{\mu} + p_{\perp}^{\mu},
\end{align}
corresponding to the normalization $n \cdot \bar n = 1$. A collinear momentum $p_c$ is then characterized by the scaling
\begin{align}
n \cdot p_c \gg \Lambda_{\rm QCD}, \qquad \bar n \cdot p_c \sim \frac{\Lambda_{\rm QCD}^2}{n \cdot p_c}, \qquad p_{c\perp} \sim \Lambda_{\rm QCD}.
\end{align}
Matrix elements of the local operators can then be further classified by their transformation properties under boosts along the $n^{\mu}$ direction, which gives rise to a further expansion in light-ray/collinear twist nonperturbative distributions. Loosely speaking, this means that for $z_{1\perp}=z_{2\perp}=0$ we can approximate (neglecting open indices for the moment)
\begin{align}
\langle \f Q(z_1, z_2) \rangle_c = \langle \f Q( \bar n \cdot z_1 \, n, \bar n \cdot z_2 n) \rangle_c \, (1 + \f O(\Lambda_{\rm QCD}^2n \cdot z_{1,2}/n \cdot p_c)),
\end{align}
where $\langle ... \rangle_c$ indicates that collinear matrix elements have been taken.

We now specify the following frame
\begin{align} \label{eq: frame}
v_{\mu} = (0,0,0,1)_{\mu}, \qquad n_{\mu} = \frac{1}{2} (1,0,0,1)_{\mu}, \qquad \bar n_{\mu} = (1,0,0,-1)_{\mu},
\end{align}
i.e.\ $v^{\mu} = (0,0,0,-1)^{\mu}$, $n^{\mu} = \frac12 (1,0,0,-1)^{\mu}$ and $\bar n^{\mu} = (1,0,0,1)^{\mu}$, so that collinear momenta point in the positive $3$-direction. The upper longitudinal indices $0$ and $3$ used in the following are therefore the contractions $X^0 = (n+\bar n/2)_{\mu} X^{\mu}$ and $X^3 = v_{\mu} X^{\mu} = (n-\bar n/2)_{\mu} X^{\mu}$. For on-shell partons with momentum $p^{\mu} = n\cdot p\,\bar n^{\mu}$ one has $F^{0i} = F^{3i} = n_{\mu}F^{\mu i}$ and $\bar u(p)\gamma^0 u(p) = \bar u(p)\gamma^3 u(p) = \bar u(p)\s n u(p)$.
Eq. \eqref{eq: factorization 1} can then be written as
\begin{align} \notag
\begin{pmatrix}
\langle [\m Q]_{\ms}(u_1v,u_2v;\mu) \rangle_c \\ \langle[\m G]_{\ms}(u_1v,u_2v;\mu) \rangle_c
\end{pmatrix}
&= \int_0^1 d\alpha \int_0^{\bar \alpha} d\beta\, \begin{pmatrix}
C_{QQ}(\alpha,\beta; L) & iu_{12} C_{QG}(\alpha,\beta;L ) \\ \frac{i}{u_{12}} C_{GQ}(\alpha,\beta;L) & C_{GG}(\alpha,\beta;L )
\end{pmatrix}
\\ \label{eq: factorization 2}
&\quad \times \begin{pmatrix}
\langle[\f Q]_{\ms}(u_{12}^{\alpha}n,u_{21}^{\beta}n;\mu) \rangle_c \\ \langle[\f G]_{\ms}(u_{12}^{\alpha}n,u_{21}^{\beta}n;\mu) \rangle_c
\end{pmatrix} + \text{power corrections} .
\end{align}
Generically, using the parametric counting $u_{12} \sim (n \cdot p_c)^{-1}$ the power corrections are of $\f O(u_{12}^2 \Lambda_{\rm QCD}^2) = \f O(\Lambda_{\rm QCD}^2/(n \cdot p_c)^2)$. For certain projections of the open indices there may be twist-three corrections that are of $\f O(\Lambda_{\rm QCD}/n \cdot p_c)$. Those corrections can be present if there is some physical momentum or spin vector which has a $\perp$ component. Considering for example spin-$0$ states, while it is not the case for the forward kinematics $\bra p ... \ket p$, for generic off-forward kinematics $\bra {p'} ... \ket p$, the power correction is enhanced to $\f O(\Lambda_{\rm QCD}/n \cdot p_c)$. The corresponding twist-three contributions to $\m Q^{(\gamma_{\perp}^{\mu}(\gamma_5))}$ for a spin-$0$ hadron have been partially (kinematic twist-three) calculated in \cite{Braun:2023alc}.

Consider now off-forward collinear hadronic matrix elements $\bra {p'} ... \ket p$ with
\begin{align}
P^{\mu} =\frac{p^{\mu} + p'^{\mu}}{2}, \qquad \Delta^{\mu} = p'^{\mu} - p^{\mu}, \qquad \xi = - \frac{n \cdot \Delta}{2n \cdot P}, \qquad t = \Delta^2\, .
\end{align}
Collinear means that $p,p' \sim p_c$, so that $|t| \sim \Lambda_{\rm QCD}^2$. With the skewness convention of Ref.~\cite{Diehl:2003ny}, we define the GPDs $\f F_Q^X$ and $\f F_G^X$ by \footnote{We imply also the definition
\begin{align}
\bra {p'} [\f Q^{(\Gamma)}]_{\ms}(u_1n,u_2n;\mu) \ket p &= 2n \cdot P \int_{-1}^1 dx\, e^{-in \cdot P((\xi-x)u_1 + (\xi + x)u_2)}\, \f F_q^{(\Gamma)}(x,\xi,t;\mu)
\end{align}
for the operator $\f Q^{(\Gamma)}$ of a single quark flavor $q$, so that $\f F_Q^V(x,\xi,t;\mu) = \frac12\sum_q[\f F_q^{(\s n)}(x,\xi,t;\mu)-\f F_q^{(\s n)}(-x,\xi,t;\mu)]$ and $\f F_Q^A(x,\xi,t;\mu) = \frac12\sum_q[\f F_q^{(\s n\gamma_5)}(x,\xi,t;\mu)+\f F_q^{(\s n\gamma_5)}(-x,\xi,t;\mu)]$.}
\begin{align} \label{eq: Hq def}
\bra {p'} [\f Q_X]_{\ms}(u_1n,u_2n;\mu) \ket p &= 2n \cdot P \int_{-1}^1 dx\, e^{-in \cdot P((\xi-x)u_1 + (\xi + x)u_2)}\, \f F_Q^X(x,\xi,t;\mu),
\\ \label{eq: Hg def}
\bra {p'} [\f G_X]_{\ms}(u_1n,u_2n;\mu) \ket p &= - (n \cdot P)^2 \int_{-1}^1 dx\, e^{-in \cdot P((\xi-x)u_1 + (\xi + x)u_2)}\, \f F_G^X(x,\xi,t;\mu),
\end{align}
The pseudo- and quasi-GPDs are defined in terms of the Euclidean generalized Ioffe-time distributions,
\begin{align} \label{eq: frak IQ}
\frak I_Q^{(\Gamma)}(\omega, \eta, u, t,\mu) &= \frac{1}{2v \cdot P} \bra{p'} [\m Q^{(\Gamma)}]_{\ms}\left ( - \frac{u}{2} v , \frac{u}{2} v ; \mu \right ) \ket p,
\\ \label{eq: frak IG}
\frak I_G^{\mu \nu \alpha \beta} (\omega, \eta, u,t, \mu) &= - \frac{1}{(v \cdot P)^2}\bra{p'} [\m G^{\mu \nu \alpha \beta}]_{\ms}\left ( - \frac{u}{2} v , \frac{u}{2} v ; \mu \right ) \ket p,
\end{align}
where
\begin{align}
\omega = u v \cdot P, \qquad \eta = - \frac{v \cdot \Delta}{2v \cdot P}.
\end{align}
Note that the $\frak I$ carry free Lorentz indices and are therefore not Lorentz invariant. We define the quasi-GPDs~\cite{Ji:2013dva,Ji:2015qla} as
\begin{align}
\frak W_Q^{(\Gamma)}(x,\eta, t, v \cdot P;\mu) &= v \cdot P \int_{-\infty}^{\infty} \frac{du}{2\pi} \, e^{iux\, v\cdot P}\, \frak I^{(\Gamma)}_Q(u v \cdot P, \eta, u , t , \mu),
\\
\frak W_G^{\mu \nu \alpha \beta}(x,\eta, t, v \cdot P;\mu) &= v \cdot P \int_{-\infty}^{\infty} \frac{du}{2\pi} \, e^{iux\, v\cdot P}\, \frak I^{\mu \nu \alpha \beta}_G(u v \cdot P, \eta, u , t , \mu)
\end{align}
with fixed $v \cdot P$, and the pseudo-GPDs~\cite{Radyushkin:2019owq} as
\begin{align}
\frak P_Q^{(\Gamma)}(x,\eta, t, u;\mu) &= \int_{-\infty}^{\infty} \frac{d\omega}{2\pi} \, e^{ix\omega}\, \frak I^{(\Gamma)}_Q(\omega, \eta, u , t , \mu),
\\
\frak P_G^{\mu \nu \alpha \beta}(x,\eta, t, u;\mu) &= \int_{-\infty}^{\infty} \frac{d\omega}{2\pi} \, e^{ix\omega}\, \frak I^{\mu \nu \alpha \beta}_G(\omega, \eta, u , t , \mu)\, .
\end{align}
Using eq. \eqref{eq: factorization 2} yields the factorization formula for quasi-GPDs,
\begin{align} \notag
\frak W_Q(x,\eta,t,v\cdot P;\mu) &= \int_{-1}^1 dy\,\Big[W_{QQ}(x,y; \eta, \tilde L)\,\f F_Q(y,\eta,t;\mu)
\\ \notag
&\hspace{25mm} + W_{QG}(x,y; \eta, \tilde L)\,\f F_G(y,\eta,t;\mu)\Big] + \text{p.c.},
\\ \notag
\frak W_G(x,\eta,t,v\cdot P;\mu) &= \int_{-1}^1 dy\,\Big[W_{GG}(x,y; \eta, \tilde L)\,\f F_G(y,\eta,t;\mu)
\\ \label{eq: quasi fact}
&\hspace{25mm} + W_{GQ}(x,y; \eta, \tilde L)\,\f F_Q(y,\eta,t;\mu)\Big] + \text{p.c.},
\end{align}
where we have suppressed superscripts for simplicity and
\begin{align}
\tilde L =  \ln \frac{(v \cdot P)^2}{\mu^2}.
\end{align}
The factorization formula for pseudo-GPDs reads
\begin{align} \notag
\frak P_Q(x,\eta,t,u;\mu) &= \int_{-1}^1 dy\,\Big[P_{QQ}(x,y; \eta, L)\,\f F_Q(y,\eta,t;\mu)
\\ \notag
&\hspace{25mm} + P_{QG}(x,y;\eta, L)\,\f F_G(y,\eta,t;\mu)\Big] + \text{p.c.},
\\ \notag
\frak P_G(x,\eta,t,u;\mu) &= \int_{-1}^1 dy\,\Big[P_{GG}(x,y; \eta, L)\,\f F_G(y,\eta,t;\mu)
\\ \label{eq: pseudo fact}
&\hspace{25mm} + P_{GQ}(x,y; \eta, L)\,\f F_Q(y,\eta,t;\mu)\Big] + \text{p.c.},
\end{align}
where we have also suppressed superscripts for simplicity and
\begin{align}
L = \ln \frac{4e^{-2\gamma_E}}{\mu^2 u^2}.
\end{align}
The explicit formulas for converting the Ioffe-time matching kernels $C_{AB}$ in eq.~\eqref{eq: factorization 2} to the quasi ($W_{AB}$) and the pseudo matching kernels ($P_{AB}$) are given in eqs. \eqref{eq: CtoW} and \eqref{eq: CtoP}, see also Ref.~\cite{Yao:2022vtp}.  
In both factorization formulas we have set $\xi = \eta$, which holds up to power corrections, and p.c.\ denotes power corrections. We provide the full one-loop results for $C,P,W$ in sections \ref{sec: position}, \ref{sec: pseudo}, \ref{sec: quasi} respectively.

It is important to remark that the definitions in eqs. \eqref{eq: frak IQ} and \eqref{eq: frak IG} and in particular the overall normalization involving $v \cdot P$ is strictly only valid at leading power in the context of corresponding definitions of the pseudo and quasi distributions. In practice, this definition is not suitable for a variety of reasons. However, since we are only interested in the matching kernels (which are purely leading-power objects), it suffices.

\section{Details of the calculation}

We have performed the calculation in the same way as in \cite{Yao:2022vtp}, so we only sketch the main steps in the following.
The coefficient function in position space can be obtained by evaluating eq. \eqref{eq: factorization 1} for quark and gluon external states with light-like momenta along $\bar n^{\mu}$, i.e.
\begin{align}
p^{\mu} = n \cdot p \, \bar n^{\mu}, \qquad p'^{\mu} = n \cdot p' \, \bar n^{\mu}.
\end{align}
With this setup one implicitly drops higher (collinear) twist operators in eq. \eqref{eq: factorization 1} and directly extracts the coefficient functions for the leading-twist sector of the quark and gluon light-ray operators respectively. In order for the higher (collinear) twist operators to give a contribution, one could consider either subleading light-cone components of $p,p'$ or consider additional external particles, see, e.g.,~\cite{Braun:2021aon,Braun:2021gvv}. In order to keep the off-forward information, one needs to consider $n \cdot p \neq n \cdot p'$. In the forward case, it is sufficient to take $n \cdot p = n \cdot p'$, since translation invariance implies that only the one-dimensional projection of the matching kernel defined in eq.~\eqref{eq: c(w)} is probed.
\begin{figure}[htbp]
\centerline{\includegraphics[width=0.18\textwidth]{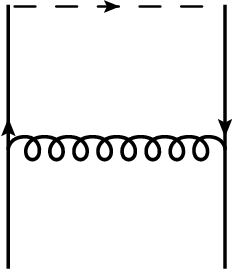}
\hspace*{3em}
\includegraphics[width=0.18\textwidth]{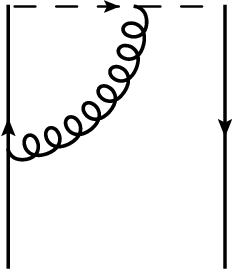}
\hspace*{3em}
\includegraphics[width=0.18\textwidth]{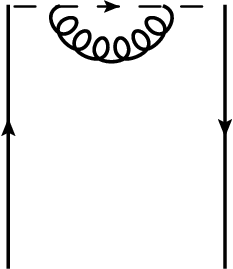}}
\caption{One-loop corrections to $C_{QQ}$. The conjugate diagram to the second one and the quark self-energy diagram are not shown. }
\label{fig:nonsin1loopns}
\end{figure}

\begin{figure}[!ht]
\begin{center}
\includegraphics[width=0.25\textwidth]{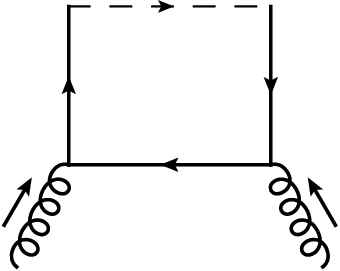}
\end{center}
\caption{One-loop correction to $C_{QG}$. The crossed diagram is not shown.}
\label{diag:qg1}
\end{figure}

\begin{figure}[h]
\begin{center}
\includegraphics[width=0.25\textwidth]{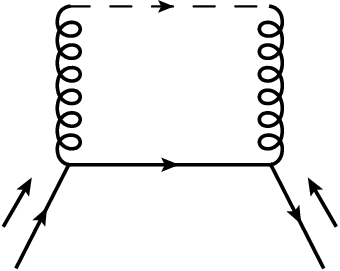}
\end{center}
\caption{One-loop correction to $C_{GQ}$. The crossed diagram is not shown.}
\label{diag:gq1}
\end{figure}

\begin{figure}[h]
\begin{center}
		\begin{overpic}[width=0.8\textwidth]{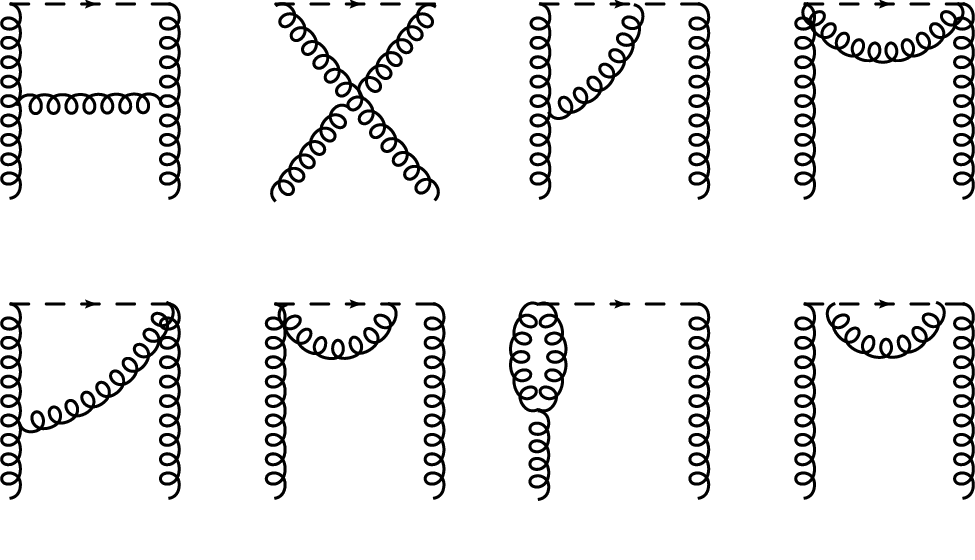}
		\end{overpic}
\end{center}
\caption{One-loop corrections to $C_{GG}$.
The conjugate diagrams and self-energy diagrams are not shown. The second diagram represents the contribution of the four-gluon vertex.}
\label{diag:gg-1}
\end{figure}

To obtain the position-space expression one first combines denominators (before taking the integral within the Wilson line segment) and then evaluates the loop integral using the master formula
\begin{align*}
\int \frac{d^dk}{i\pi^{d/2}} \frac{1}{(k^2 + i0)^a} e^{ik \cdot x} =  (-1)^{-a} \frac{\Gamma(2  - a -\epsilon)}{\Gamma(a)}  (-x^2/4)^{\epsilon + a - 2 },
\end{align*}
where any remaining factors of $k^{\mu}$ can be written as coordinate space derivatives acting on the exponential. The resulting expression still involves factors $n \cdot p$ and $n\cdot p'$, which have to be rewritten by using integration-by-parts in the form of the generic phase factor $e^{iu_{12}^{\alpha} v \cdot p' - i u_{21}^{\beta} v \cdot p} = e^{iu_{12}^{\alpha} n \cdot p' - i u_{21}^{\beta} n \cdot p}$. When summing up the diagrams, after various (non-trivial) cancellations, one can write the result in the form of eq. \eqref{eq: factorization 1}, where the coefficients can be written as
\begin{align} \label{eq: C form}
C(\alpha ,\beta,L) = f(\alpha, \beta,L) + \left [ g_1(\alpha,L) \right ]_+ \delta(\beta) + \left[ g_2(\beta,L) \right ]_+ \delta(\alpha) + h(L) \, \delta(\alpha) \delta(\beta),
\end{align}
where $f$ is a polynomial and $g_1,g_2$ are rational functions with at most a simple pole at $\alpha = 0$ and logarithms in the numerator. The plus distribution is defined by
\begin{align}
\int_0^1 d\alpha \, [g(\alpha)]_+ \varphi(\alpha) = \int_0^1 d\alpha \, g(\alpha) [\varphi(\alpha) - \varphi(0)]\,, 
\end{align}
so that the convolutions between the coefficient function and the collinear distributions are finite.
Note that terms involving the contributions supported on the hypotenuse
\begin{align} \label{eq: hypo terms}
C(\alpha,\beta) \supset g(\alpha)\delta(1 - \alpha - \beta) + h_1 \delta(\alpha) \delta(\bar \beta) + h_2 \delta(\bar \alpha) \delta(\beta)
\end{align}
may appear in intermediate steps, but they cancel when everything is summed up. To investigate the origin of this non-trivial cancellation, rewrite the OPE eq. \eqref{eq: OPE} in a different form (here for $\m Q^{(\gamma^{\mu})}$, but this is utterly analogous for the other Dirac structures and gluons)
\begin{align} \notag
[\m Q^{(\gamma^\mu)}]_{\ms}(u_1v,u_2v;\mu) &= \sum_{n,m=0}^\infty \frac{1}{n!\,m!}\sum_{l=0}^m\binom{m}{l}\,u_{12}^{n+l}\,u_2^{m-l}\; d^{\mu\nu}_{nl}
\\ \label{eq:towers}
&\quad \times (v\cdot\partial)^m v^{\mu_1} \ldots v^{\mu_n} [Q^{(\gamma_\nu)}_{\mu_1 \ldots \mu_n}]_{\ms} + \cdots,
\end{align}
where $Q^{(\gamma^{\mu})}_{\mu_1 \ldots \mu_n}$ are the local twist-2 quark operators in eq. \eqref{eq: localQ} with only $\overleftarrow D$'s and
\begin{align}
d_{nl}^{\mu\nu} = \int_0^1 d\alpha\int_0^{\bar\alpha}d\beta\; C^{\mu\nu}(\alpha,\beta;L)\,(1-\alpha-\beta)^n\beta^l = \sum_{i=0}^n\binom{n}{i}(-1)^{n-i}\,c^{\mu\nu}_{i,\,n-i+l}.
\label{eq:dnl}
\end{align}
The terms in eq. \eqref{eq: hypo terms} therefore probe only $d_{0l}$, which are the coefficients of the pure total derivative operators $(v \cdot \p)^m \bar q\gamma^{\nu} q$. The index $n$ in $d_{nl}$ corresponds to the spin of the local operator ($Q^{(\gamma^{\nu})}_{\mu_1 \ldots \mu_n}$ having spin $n+1$), so the absence of hypotenuse terms is therefore equivalent to the statement that $d_{0l}$ is given by the analytic continuation of $d_{nl}$ from $n \geq 1$ to $n = 0$ (note that for fixed $l$, the terms in eq. \eqref{eq: C form} give analytic dependence on $n$ in $d_{nl}$). Potentially related statements can be found in different contexts \cite{Caron-Huot:2017vep,Kravchuk:2018htv,Brodsky:2008qu,Kumericki:2007sa,Muller:2015vha,Burkardt:1995ts,Burkardt:2001iy,Aslan:2018tff,Bhattacharya:2020jfj}, but we could not find this being stated anywhere let alone proven.

Two subtleties arise with the usage of dimensional regularization. Firstly, we have to specify the $\gamma_5$ prescription, and secondly, the Levi-Civita tensor and the transverse index sums have to be continued to $d = 4-2\epsilon$ dimensions. Neither is a matter of bookkeeping only: the light-ray matrix elements in on-shell massless parton states contain collinear poles, so that $\f O(\epsilon)$ terms of the numerator algebra generate finite contributions to the coefficient functions. This $\f O(\epsilon)$ term is present when different $\gamma^5$ and four-dimensional Levi-Civita tensor prescriptions are used in $d=4-2\epsilon$ dimensions.

We use an anticommuting $\gamma_5$~\cite{Chanowitz:1979zu} on open quark lines. In the quark-quark diagrams $\gamma_5$ can then always be moved to the end of the Dirac string, and the projection onto the structure $\s n\gamma_5$ of the light-ray operator only involves $\gamma_5^2 = 1$. The numerator algebra for $\Gamma = \gamma^a\gamma_5$ is therefore the same as for $\Gamma = \gamma^a$, which is why $C_{QQ}^{A,a} = C_{QQ}^{V,a}$ and $Z_{QQ}^A = Z_{QQ}^V$, and why $Z_Q$ does not depend on $\Gamma$. At one loop this reproduces the standard $\ms$ quark helicity distributions, which are defined in the scheme of 't~Hooft, Veltman, Breitenlohner and Maison (HVBM)~\cite{tHooft:1972tcz,Breitenlohner:1977hr} supplemented by the finite renormalization that restores helicity conservation for the non-singlet operator~\cite{Larin:1993tq,Vogelsang:1995vh}. The only closed quark loop containing $\gamma_5$ is the one contributing to $C_{QG}^{A,a}$. There an anticommuting $\gamma_5$ is incompatible with the cyclicity of the trace, and the resulting $\f O(\epsilon)$ ambiguity would multiply a collinear pole. We evaluate this trace with $\gamma_5$ kept at the operator vertex in the form~\cite{Larin:1993tq}
\begin{align} \label{eq: Larin}
\gamma^\mu\gamma_5 = -\frac{i}{6}\,\epsilon^{\mu\nu\rho\sigma}\gamma_\nu\gamma_\rho\gamma_\sigma ,
\end{align}
which is equivalent to the HVBM treatment at this order. The finite renormalization that accompanies eq.~\eqref{eq: Larin} acts on the quark operator, whose tree-level matrix element in gluon states vanishes, so it does not enter $C_{QG}^{A,a}$ at one loop.

The Levi-Civita tensor enters through $\epsilon_\perp$ in the helicity light-ray operator $\f G_A$ and in the projections $i\epsilon_{\perp ij}$ of the space-like gluon operator. Every amplitude in the helicity sector contains exactly two pseudotensor objects: two $\gamma_5$ in the quark-quark channel, two $\epsilon_\perp$ in the gluon-gluon channel (one from the projection of $\m G$ and one from $\f G_A$), and one of each in the mixing channels. We eliminate pairs of the $\epsilon_\perp$ tensor before the $d$-dimensional algebra is carried out, so that $\epsilon$ never has to be continued to $d$ dimensions. This is possible because a product of two $\epsilon_\perp$ is replaced using its four-dimensional identity, 
\begin{align} \label{eq: epsperp product}
\epsilon_\perp^{\mu\nu}\epsilon_\perp^{\rho\sigma} = g_\perp^{\mu\rho} g_\perp^{\nu\sigma} - g_\perp^{\mu\sigma} g_\perp^{\nu\rho} ,
\end{align}
extended to $d$ dimensions with $d$-dimensional $g_\perp$ on the right-hand side, and a $\gamma_5$ is paired with $\epsilon_\perp$ by means of eq.~\eqref{eq: Larin}, which in four dimensions gives the following identities for the light-ray structure
\begin{align} \label{eq: nslash gamma5}
\s n\gamma_5 = -\frac{i}{2}\,\epsilon_{\perp ij}\,\s n\gamma_\perp^i\gamma_\perp^j ,
\qquad
\frac12\,\s n\,[\gamma_\perp^i,\gamma_\perp^j] = i\epsilon_\perp^{ij}\,\s n\gamma_5 .
\end{align}
In effect, all helicity projections are antisymmetric parts with respect to the transverse indices. In practice we extract the antisymmetric (and, for the transversity sector, the symmetric traceless) parts by contracting with two orthogonal transverse auxiliary vectors. Since antisymmetric and symmetric transverse tensors do not mix, this treatment of $\epsilon_\perp$ is unambiguous: the same coefficients are obtained if $\epsilon_\perp$ is kept four-dimensional and its indices are restricted to the two physical transverse directions.

Transverse indices run over $d-2$ values, so that $g_{\perp\mu}^{\ \ \ \mu} = d-2$. This affects the sums in $g_{\perp ij}\m G^{aibj}$, $\m G^{ijij}$ and $g_{\perp kl}\m G^{kilj}$, the trace subtraction in $\tau_\perp$ in eq.~\eqref{eq:tau}, and the corresponding light-ray operators. The $d$-dimensional versions of the definitions of section~\ref{sec: review} are, as in Ref.~\cite{Yao:2022vtp, Ji:2023xzk}, $g_\perp^{\mu\nu}$ unchanged and
\begin{align} \label{eq: tau d dim}
\tau_\perp^{\mu\nu\rho\sigma} = \frac12\left( g_\perp^{\mu\rho} g_\perp^{\nu\sigma} + g_\perp^{\mu\sigma} g_\perp^{\nu\rho} \right) - \frac{1}{d-2}\, g_\perp^{\mu\nu} g_\perp^{\rho\sigma} ,
\end{align}
while $\f G_A$ and $\f Q_A$ are replaced by the antisymmetric tensors
\begin{align} \notag
\f G_A^{\rho\sigma}(u_1n,u_2n) &= \frac12\, n_\mu n_\alpha \left( g_{\perp\ \nu}^{\ \rho}\, g_{\perp\ \beta}^{\ \sigma} - g_{\perp\ \nu}^{\ \sigma}\, g_{\perp\ \beta}^{\ \rho} \right) \f G^{\mu\nu\alpha\beta}(u_1n,u_2n) ,
\\ \label{eq: helicity tensors}
\f Q_A^{\rho\sigma}(u_1n,u_2n) &= \f Q_A(u_1n,u_2n)\Big|_{\s n\gamma_5 \,\to\, -\frac14 \s n [\gamma_\perp^\rho,\gamma_\perp^\sigma]} ,
\end{align}
which in four dimensions reduce to $\f X_A^{\rho\sigma} = -\frac{i}{2}\epsilon_\perp^{\rho\sigma}\f X_A$, i.e.\ $\f X_A = i\epsilon_{\perp\rho\sigma}\f X_A^{\rho\sigma}$ for $\f X = \f G, \f Q$. The product of two transverse metrics then decomposes into the vector, axial-vector and transversity sectors as
\begin{align} \label{eq: gperp gperp decomposition}
g_\perp^{\mu\rho} g_\perp^{\nu\sigma} = \frac{1}{d-2}\, g_\perp^{\mu\nu} g_\perp^{\rho\sigma} + \frac12\left( g_\perp^{\mu\rho} g_\perp^{\nu\sigma} - g_\perp^{\mu\sigma} g_\perp^{\nu\rho} \right) + \tau_\perp^{\mu\nu\rho\sigma} ,
\end{align}
where the three terms are mutually orthogonal projectors on rank-two transverse tensors; in four dimensions eq.~\eqref{eq: gperp gperp decomposition} becomes $\frac12 g_\perp^{\mu\nu} g_\perp^{\rho\sigma} + \frac12 \epsilon_\perp^{\mu\nu}\epsilon_\perp^{\rho\sigma} + \tau_\perp^{\mu\nu\rho\sigma}$. Correspondingly, in the $d$-dimensional calculation the transverse indices $k,l$ of the space-like operators in section~\ref{sec: position} run over $d-2$ values. Then, $i\epsilon_{\perp ij}\m G^{aibj}$ is replaced by $\frac 12(\m G^{akbl} - \m G^{albk})$ and $i\epsilon_{\perp ij}\m G^{03ij}$ by $\m G^{03kl}$, and $\f G_A$, $\f Q_A$ are replaced by $\f G_A^{kl}$, $\f Q_A^{kl}$ in eq.~\eqref{eq: helicity tensors}. Contracting with $i\epsilon_{\perp kl}$ at $d = 4$ gives back the corresponding four-dimensional space-like operators. 

For the light-ray operators, the $d$-dimensional definitions above are part of the definition of the $\ms$ scheme: changing them at $\f O(\epsilon)$ would amount to a finite renormalization through their UV poles, i.e.\ to GPDs in a different scheme. For the space-like operators, whose renormalized matrix elements are finite at $d = 4$, the $d$-dimensional continuation is immaterial in principle, since all transverse components entering a given projection at fixed longitudinal indices share the same multiplicative renormalization factors, as shown in eqs.~\eqref{eq:Q-renormalization} and~\eqref{eq:G-renormalization}. An $\f O(\epsilon)$ change of their definition must, however, be kept consistently, including in the tree-level coefficient, whose $\f O(\epsilon)$ part multiplies the collinear poles of the light-ray matrix elements. Summing over $d-2$ transverse directions on both sides keeps the tree-level coefficients equal to $\delta(\alpha)\delta(\beta)$ and the three sectors orthogonal. A sum over only the two physical directions in $g_{\perp ij}\m G^{aibj}$ at $d=4$ on the left-hand side of eq.~\eqref{eq: factorization 2} would instead give the tree-level coefficient $\frac{2}{d-2}\,\delta(\alpha)\delta(\beta)$ and, at $\f O(\epsilon)$, an admixture of the transversity sector.

\section{Main results}

In the following we present the one-loop matching kernels $C,P,W$. Longitudinal indices are denoted by $a,b \in \{0,3\}$, understood as upper indices in the frame of eq.~\eqref{eq: frame}, and transverse indices by $i,j,k,l \in \{1,2\}$, and repeated transverse indices are summed over.
The operators on the left-hand side are renormalized as described in section~\ref{sec: review}, and throughout this section we omit terms of $\f O(\alpha_s^2)$ and contributions of higher (collinear) twist operators. We use $\gamma_5 = i\gamma^0\gamma^1\gamma^2\gamma^3$ and $\epsilon^{0123} = 1$, so that $\epsilon_\perp^{12} = -1$.

\subsection{Result for the matching kernels in position space} \label{sec: position}

For the quark operators, the leading-twist projections are obtained for $\Gamma \in \{\gamma^a, \gamma^a\gamma_5, \gamma^a\gamma_\perp^\rho\}$. For a given quark flavor they match onto the light-ray operators as \footnote{Recall that $\f Q_X$, see eq. \eqref{eq: fQV}, is defined with a flavor sum and $\f Q^{(\Gamma)}$ is defined for a specific quark flavor without the sum.}
\begin{align} \notag
[\m Q^{(\gamma^a)}]_{\ms}(u_1v,u_2v;\mu) &= \int_0^1 d\alpha \int_0^{\bar\alpha} d\beta\, \Big \{ C_{QQ}^{V,a}(\alpha,\beta;L)\, [\f Q^{(\s n)}]_{\ms}(u_{12}^\alpha n,u_{21}^\beta n;\mu)
\\ \label{eq: res QV}
&\hspace{30mm} + i u_{12}\, C_{QG}^{V,a}(\alpha,\beta;L)\, [\f G_V]_{\ms}(u_{12}^\alpha n,u_{21}^\beta n;\mu) \Big \},
\\ \notag
[\m Q^{(\gamma^a\gamma_5)}]_{\ms}(u_1v,u_2v;\mu) &= \int_0^1 d\alpha \int_0^{\bar\alpha} d\beta\, \Big \{ C_{QQ}^{A,a}(\alpha,\beta;L)\, [\f Q^{(\s n\gamma_5)}]_{\ms}(u_{12}^\alpha n,u_{21}^\beta n;\mu)
\\ \label{eq: res QA}
&\hspace{30mm} + i u_{12}\, C_{QG}^{A,a}(\alpha,\beta;L)\, [\f G_A]_{\ms}(u_{12}^\alpha n,u_{21}^\beta n;\mu) \Big \},
\\ \label{eq: res QT}
[\m Q^{(\gamma^a\gamma_\perp^\rho)}]_{\ms}(u_1v,u_2v;\mu) &= \int_0^1 d\alpha \int_0^{\bar\alpha} d\beta\, C_{QQ}^{T,a}(\alpha,\beta;L)\, [\f Q^{(\s n\gamma_\perp^\rho)}]_{\ms}(u_{12}^\alpha n,u_{21}^\beta n;\mu),
\end{align}
where, consistent with $Z_{QG}^T = 0$, the transversity operator does not mix with gluons. For $X \in \{V,A,T\}$ the quark-quark coefficient functions read
\begin{align} \notag
C_{QQ}^{X,a}(\alpha,\beta;L) &= \delta(\alpha)\delta(\beta) + \frac{\alpha_s C_F}{2\pi} \Bigg \{ \delta(\beta) \left [ \frac{\bar\alpha}{\alpha}(L-1) - \frac{2\ln\alpha}{\alpha} \right ]_+
\\ \notag
&\quad + \delta(\alpha) \left [ \frac{\bar\beta}{\beta}(L-1) - \frac{2\ln\beta}{\beta} \right ]_+ + (2-2L)\,\delta(\alpha)\delta(\beta)
\\ \label{eq: CQQ}
&\quad + \begin{cases} L + 1 + 2\delta^{a3}, & X = V, A, \\ 0, & X = T, \end{cases} \Bigg \}
\end{align}
and the quark-gluon coefficient functions are
\begin{align} \label{eq: CQGV}
C_{QG}^{V,a}(\alpha,\beta;L) &= - \frac{\alpha_s T_F}{\pi} \Big \{ (\bar\alpha\bar\beta + 3\alpha\beta) L + 4\delta^{a3}\alpha\beta \Big \},
\\ \label{eq: CQGA}
C_{QG}^{A,a}(\alpha,\beta;L) &= \frac{\alpha_s T_F}{\pi}\, (1-\alpha-\beta) L.
\end{align}
Since $C_{QG}^{X,a}(\alpha,\beta) = C_{QG}^{X,a}(\beta,\alpha)$ and $\f G_{V}(u_1,u_2) = \f G_{V}(u_2,u_1)$, $\f G_{A}(u_1,u_2) = -\f G_{A}(u_2,u_1)$, the gluon contributions drop out of the charge-conjugation-odd combinations $[\m Q^{(\gamma^a)}](u_1v,u_2v) + [\m Q^{(\gamma^a)}](u_2v,u_1v)$ and $[\m Q^{(\gamma^a\gamma_5)}](u_1v,u_2v) - [\m Q^{(\gamma^a\gamma_5)}](u_2v,u_1v)$, as required. For the flavor-singlet combinations of ${\m Q}_V$ and ${\m Q}_A$ defined analogously to $\f Q_V$ and $\f Q_A$, the quark-gluon coefficient functions are multiplied by $n_f$, in accordance with $Z_{QG}^{V,A}$ in Appendix~\ref{app: Zs}.

For the gluon operators with one longitudinal and one transverse index on each field strength, the three transverse projections match onto the corresponding light-ray operators,
\begin{align} \notag
g_{\perp ij}\, [\m G^{aibj}]_{\ms}(u_1v,u_2v;\mu) &= \int_0^1 d\alpha \int_0^{\bar \alpha} d\beta\, \bigg \{ C_{GG}^{V,ab}(\alpha,\beta;L)\, [\f G_V]_{\ms}(u_{12}^{\alpha}n,u_{21}^{\beta}n;\mu)
\\ \label{eq: res V}
&\hspace{30mm} + \frac{i}{u_{12}}\, C_{GQ}^{V,ab}(\alpha,\beta;L)\, [\f Q_V]_{\ms}(u_{12}^{\alpha}n,u_{21}^{\beta}n;\mu) \bigg \},
\\ \notag
i\epsilon_{\perp ij}\, [\m G^{aibj}]_{\ms}(u_1v,u_2v;\mu) &= \int_0^1 d\alpha \int_0^{\bar \alpha} d\beta\, \bigg \{ C_{GG}^{A,ab}(\alpha,\beta;L)\, [\f G_A]_{\ms}(u_{12}^{\alpha}n,u_{21}^{\beta}n;\mu)
\\ \label{eq: res A}
&\hspace{30mm} + \frac{i}{u_{12}}\, C_{GQ}^{A,ab}(\alpha,\beta;L)\, [\f Q_A]_{\ms}(u_{12}^{\alpha}n,u_{21}^{\beta}n;\mu) \bigg \},
\\ \label{eq: res T}
\tau_{\perp ij}^{\rho\sigma}\, [\m G^{aibj}]_{\ms}(u_1v,u_2v;\mu) &= \int_0^1 d\alpha \int_0^{\bar \alpha} d\beta\, C_{GG}^{T,ab}(\alpha,\beta;L)\, [\f G_T^{\rho\sigma}]_{\ms}(u_{12}^{\alpha}n,u_{21}^{\beta}n;\mu),
\end{align}
where, consistent with $Z_{GQ}^T = 0$, the transversity projection does not mix with quark operators. The gluon-gluon coefficient functions read
\begin{align} \notag
C_{GG}^{X,ab}(\alpha,\beta;L) &= \delta(\alpha)\delta(\beta) + \frac{\alpha_s C_A}{2\pi} \Bigg \{ \delta(\beta) \left [ \frac{\bar \alpha^2}{\alpha} L - \frac{2(\bar \alpha + \ln \alpha)}{\alpha} + \delta^{a3}\, \frac{1-\alpha^2}{\alpha} \right ]_+
\\ \notag
&\quad + \delta(\alpha) \left [ \frac{\bar \beta^2}{\beta} L - \frac{2(\bar \beta + \ln \beta)}{\beta} + \delta^{b3}\, \frac{1-\beta^2}{\beta} \right ]_+
\\ \notag
&\quad + \left ( 2 - 2L - \frac{L}{2} \left ( \delta^{a3} + \delta^{b3} \right ) \right ) \delta(\alpha)\delta(\beta)
\\ \label{eq: CGG}
&\quad + \begin{cases}
4(1-\alpha-\beta+3\alpha\beta)L + 6(1-\alpha-\beta) + 4(5+\delta^{ab})\alpha\beta, & X = V,
\\
2(1-\alpha-\beta)(1+2L), & X = A,
\\
2(1-\alpha-\beta) + 4\alpha\beta + 4\delta^{a3}\alpha \bar \beta + 4 \delta^{b3} \beta \bar \alpha, & X = T,
\end{cases} \Bigg \}
\end{align}
The terms proportional to $\delta(\beta)$ [$\delta(\alpha)$], in which only the field strength at $u_1$ [$u_2$] is displaced, depend only on the longitudinal index $a$ [$b$] of that field strength, and they are the same for all three projections. The gluon-quark coefficient functions are
\begin{align}
C_{GQ}^{V,ab}(\alpha,\beta;L) &= \frac{\alpha_s C_F}{\pi} \Big \{ L + 2 + \delta^{ab} - \delta^{b3}\,\delta(\alpha) - \delta^{a3}\,\delta(\beta) + \frac{L+1}{2}\, \delta(\alpha)\delta(\beta) \Big \},
\\
C_{GQ}^{A,ab}(\alpha,\beta;L) &= \frac{\alpha_s C_F}{\pi} \Big \{ L - \delta^{ab} + \delta^{b3}\,\delta(\alpha) + \delta^{a3}\,\delta(\beta) - \frac{L}{2}\, \delta(\alpha)\delta(\beta) \Big \}.
\end{align}
All coefficient functions are subject to two non-trivial checks. First, charge conjugation for the quark operators and the identities $\m G^{aibj}(z_1,z_2) = \m G^{bjai}(z_2,z_1)$ and $\f G^{ij}(u_1,u_2) = \f G^{ji}(u_2,u_1)$ for the gluon operators imply $C_{QQ}^{X,a}(\alpha,\beta) = C_{QQ}^{X,a}(\beta,\alpha)$, $C_{QG}^{X,a}(\alpha,\beta) = C_{QG}^{X,a}(\beta,\alpha)$, as well as $C_{GG}^{X,ab}(\alpha,\beta) = C_{GG}^{X,ba}(\beta,\alpha)$ and $C_{GQ}^{X,ab}(\alpha,\beta) = C_{GQ}^{X,ba}(\beta,\alpha)$, which is manifest in the expressions above. Second, we have verified that their $L$-dependence agrees with the renormalization group equation implied by the renormalization factors $Z_Q$ and $Z_G$ of section~\ref{sec: review} and the renormalization kernels of Appendix~\ref{app: Zs}.

For the special cases of $\Gamma = \gamma^0$, $\gamma^3\gamma_5$ and $\gamma^0\gamma_\perp^\rho\gamma_5$, our quark coefficient functions agree with those of Ref.~\cite{Yao:2022vtp}, and we also reproduce the results of Ref.~\cite{Yao:2022vtp} for the gluon operator considered there, including the gluon-quark mixing term. In the forward limit our results agree with those of Ref.~\cite{Monahan:2026skv}, and they confirm the finite difference, given by a polynomial common to all index combinations, between the coordinate-space kernels of Ref.~\cite{Monahan:2026skv} and those of Refs.~\cite{Balitsky:2019krf,Balitsky:2021qsr}.

Gluon projections with an odd number of transverse indices do not match onto the leading-twist light-ray operators, since no transverse vector is available to carry the remaining transverse index on the side of the light-ray operators. The components with zero or four transverse indices are of higher collinear twist at tree level, but they acquire a leading-twist contribution at one loop,
\begin{align} \notag
[\m G^{0303}]_{\ms}(u_1v,u_2v;\mu) &= \frac{1}{2} [\m G^{ijij}]_{\ms}(u_1v,u_2v;\mu)
\\  \notag
&= \frac{\alpha_s}{\pi} \int_0^1 d\alpha \int_0^{\bar \alpha} d\beta\, \bigg \{ C_A (1-\alpha-\beta+4\alpha\beta)\, [\f G_V]_{\ms}(u_{12}^{\alpha}n,u_{21}^{\beta}n;\mu)
\\ \label{eq: res 0303}
&\quad + \frac{i}{u_{12}}\, C_F\, [\f Q_V]_{\ms}(u_{12}^{\alpha}n,u_{21}^{\beta}n;\mu) \bigg \},
\end{align}
whereas the projections of $g_{\perp kl}[\m G^{kilj}]_{\ms}$ onto $i\epsilon_{\perp ij}$ and $\tau_{\perp ij}^{\rho\sigma}$ vanish at this order for the leading-twist light-ray operator matching. Note that the right-hand sides of eqs.~\eqref{eq: res 0303} and~\eqref{eq: res 03ij} include only the leading-twist light-ray operator contribution. The remaining components with two transverse indices carry both of them on the same field strength, $\m G^{03ij}$ and $\m G^{ij03}$. Since $F^{ij}$ is antisymmetric, their $g_{\perp ij}$ and $\tau^{\rho\sigma}_{\perp ij}$ projections vanish identically. The $i\epsilon_{\perp ij}$ projection is of higher collinear twist at tree level, but at one loop it matches onto the helicity light-ray operators,
\begin{align} \notag
i\epsilon_{\perp ij}\, [\m G^{03ij}]_{\ms}(u_1v,u_2v;\mu) &= \frac{2\alpha_s}{\pi} \int_0^1 d\alpha \int_0^{\bar \alpha} d\beta\, \bigg \{ C_A (1-\alpha-\beta)\, [\f G_A]_{\ms}(u_{12}^{\alpha}n,u_{21}^{\beta}n;\mu)
\\ \label{eq: res 03ij}
&\quad + \frac{i}{u_{12}}\, C_F\, [\f Q_A]_{\ms}(u_{12}^{\alpha}n,u_{21}^{\beta}n;\mu) \bigg \}.
\end{align}
The projection of $\m G^{ij03}$ follows from $\m G^{ij03}(z_1,z_2) = \m G^{03ij}(z_2,z_1)$. Since $\f G_A(u_1,u_2) = -\f G_A(u_2,u_1)$ and $\f Q_A(u_1,u_2) = \f Q_A(u_2,u_1)$, both of its coefficient functions are those of eq.~\eqref{eq: res 03ij} with the opposite sign. Hence the symmetric combination $i\epsilon_{\perp ij}[\m G^{03ij}+\m G^{ij03}]_{\ms}$ has no leading-twist part at this order, whereas $i\epsilon_{\perp ij}[\m G^{03ij}-\m G^{ij03}]_{\ms}$ does. Such components enter, e.g., the polarized gluon combinations of Ref.~\cite{Balitsky:2021cwr}, which contain $F_{ij}\widetilde F_{ij}$ with $\widetilde F_{12}\propto F^{03}$. Since none of the components in eqs.~\eqref{eq: res 0303} and \eqref{eq: res 03ij} has a tree-level term, their coefficient functions are free of logarithms $L$.

\subsection{Result for the matching kernels for pseudo-GPDs} \label{sec: pseudo}
Writing out eq. \eqref{eq: pseudo fact} explicitly for each polarization channel, we obtain for the quark and gluon operators
\begin{align} \notag
\frak P_Q^{(\gamma^a)}(x,\xi, t, u, \mu) &= \int_{-1}^1 dy \, \big( P_{QQ}^{V,a}(x,y;\xi,L)  \f F_q^{(\s n)}(y,\xi,t, \mu)
\\ \notag
&\hspace{25mm} + P_{QG}^{V,a}(x,y;\xi,L) \, \f F_G^V(y,\xi,t, \mu) \big),
\\ \notag
\frak P_Q^{(\gamma^a \gamma_5)}(x,\xi, t, u, \mu) &= \int_{-1}^1 dy \, \big( P_{QQ}^{A,a} (x,y;\xi,L) \, \f F_q^{(\s n \gamma_5)}(y,\xi,t, \mu)
\\ \notag
&\hspace{25mm} + P_{QG}^{A,a}(x,y;\xi,L) \, \f F_G^{A}(y,\xi,t, \mu) \big),
\\ \notag
\frak P_Q^{(\gamma^a\gamma_{\perp}^{\rho})}(x,\xi, t, u, \mu) &= \int_{-1}^1 dy\, P_{QQ}^{T,a}(x,y;\xi,L)\, \f F_q^{(\s n \gamma_{\perp}^{\rho})}(y,\xi,t, \mu),
\\ \notag
g_{\perp ij}\, \frak P_G^{aibj}(x,\xi, t, u, \mu) &= \int_{-1}^1 dy \,  \big( P_{GG}^{V,ab}(x,y;\xi,L)\, \f F_G^{V}(y,\xi,t,\mu)
\\ \notag
&\hspace{25mm} + P_{GQ}^{V,ab}(x,y;\xi,L)\, \f F_Q^{V}(y,\xi,t,\mu) \big),
\\ \notag
i\epsilon_{\perp ij}\, \frak P_G^{aibj}(x,\xi, t, u, \mu) &= \int_{-1}^1 dy \, \big( P_{GG}^{A,ab}(x,y;\xi,L)\, \f F_G^{A}(y,\xi,t,\mu)
\\ \notag
&\hspace{25mm} + P_{GQ}^{A,ab}(x,y;\xi,L)\, \f F_Q^{A}(y,\xi,t,\mu) \big),
\\ \notag
i\epsilon_{\perp ij}\, \frak P_G^{03ij}(x,\xi, t, u, \mu) &= \int_{-1}^1 dy \, \big( P_{GG}^{03ij}(x,y;\xi)\, \f F_G^{A}(y,\xi,t,\mu)
\\ \notag
&\hspace{25mm} + P_{GQ}^{03ij}(x,y;\xi)\, \f F_Q^{A}(y,\xi,t,\mu) \big),
\\
\tau_{\perp ij}^{\rho\sigma}\, \frak P_G^{aibj}(x,\xi, t, u, \mu) &=  \int_{-1}^1 dy \,  P_{GG}^{T,ab}(x,y;\xi,L)\, \f F_G^{T,\rho \sigma}(y,\xi,t,\mu).
\end{align}
Defining
\begin{align}\label{def:chi}
\chi(\alpha,\beta) &= (1-\alpha-\beta)\,y + (\alpha-\beta)\,\xi,
\end{align}
the pseudo-GPD matching kernels $P$ are related to the position-space kernels $C$ by
\begin{align} \notag
P_{QQ}(x,y;\xi,L) &= \int_0^1 d\alpha\, \int_0^{\bar \alpha} d\beta\, C_{QQ}(\alpha,\beta;L)\,\delta(x-\chi(\alpha,\beta)),
\\ \notag
P_{QG}(x,y;\xi,L) &= \frac12\int_0^1 d\alpha\, \int_0^{\bar \alpha} d\beta\, C_{QG}(\alpha,\beta;L)\,\delta'(x-\chi(\alpha,\beta)),
\\ \notag
P_{GG}(x,y;\xi,L) &= \int_0^1 d\alpha\, \int_0^{\bar \alpha} d\beta\, C_{GG}(\alpha,\beta;L)\,\delta(x-\chi(\alpha,\beta)),
\\ \label{eq: CtoP}
P_{GQ}(x,y;\xi,L) &= -\int_0^1 d\alpha\, \int_0^{\bar \alpha} d\beta\, C_{GQ}(\alpha,\beta;L)\,{\rm sgn}(x-\chi(\alpha,\beta)),
\end{align}
where
\begin{align}
L = \ln\frac{4e^{-2\gamma_E}}{\mu^2u^2}.
\end{align}
The Fourier transform is most easily performed by letting the position-space kernels act on an auxiliary GPD function. Let $F(y)$ denote the auxiliary GPD in eq.~\eqref{eq: pseudo fact}, continued by $F(y) = 0$ for $|y| > 1$. The polynomial $f(\alpha,\beta)$ and the term $h\,\delta(\alpha)\delta(\beta)$ in eq.~\eqref{eq: C form} can be evaluated directly. In the term $[g_1(\alpha)]_+\delta(\beta)$ only the field at $u_1$ is displaced, and its contribution to the pseudo-GPD is
\begin{align} \notag
\int_0^1 d\alpha\, \big[g_1(\alpha)\big]_+\, \frac{1}{\bar\alpha}\, F\Big(\frac{x-\alpha\xi}{\bar\alpha}\Big) &= \int_{-\infty}^{\infty} dy\, \frac{\theta\big((x-\xi)(y-x)\big)}{|y-\xi|}\, g_1\Big(\frac{y-x}{y-\xi}\Big)
\\ \label{eq: edge FT}
&\quad \times \Big[F(y) - \frac{x-\xi}{y-\xi}\, F(x)\Big],
\end{align}
where we have substituted $\bar\alpha = (x-\xi)/(y-\xi)$. The term $[g_2(\beta)]_+\delta(\alpha)$ gives the same with $\xi \to -\xi$. The ratio $(x\mp\xi)/(y\mp\xi)$ takes the place of the ratio $x/y$ of parton distributions, to which it reduces at $\xi = 0$, and the subtraction in eq.~\eqref{eq: edge FT} is the plus prescription in this ratio. We denote it by $[\ldots]_{x_0}$ with $x_0 = \pm\xi$,
\begin{align} \label{eq: plus x0}
\int_{-\infty}^{\infty} dy\, \big[K(x,y)\big]_{x_0} F(y) = \int_{-\infty}^{\infty} dy\, K(x,y)\Big[F(y) - \frac{x-x_0}{y-x_0}\, F(x)\Big].
\end{align}
The weight $(x-x_0)/(y-x_0)$ of the subtraction is fixed by $\int dy\, \delta(x-\bar\alpha y-\alpha x_0)\,(x-x_0)/(y-x_0) = 1$ for all $\alpha$. The integrand in eq.~\eqref{eq: plus x0} is integrable at $y = x$, and for $|y| > 1$ only the subtraction term contributes. The function $\theta\big((x-x_0)(y-x)\big)$ restricts $x$ to lie between $x_0$ and $y$, and $\theta\big((x-x_0)(x-y)\big)$ restricts it to lie outside this interval. The quark-in-quark pseudo-GPD matching kernel reads
\begin{align} \notag
P_{QQ}^{X,a} &= \delta(x-y) + \frac{\alpha_s C_F}{2\pi}\Bigg\{ \bigg[\theta\big((x-\xi)(y-x)\big)\bigg(\frac{(L-1)\,|x-\xi|}{|x-y|\,|y-\xi|} - \frac{2}{|x-y|}\ln\frac{|x-y|}{|y-\xi|}\bigg)\bigg]_{\xi}
\\ \notag
&\hspace{20mm} + \bigg[\theta\big((x+\xi)(y-x)\big)\bigg(\frac{(L-1)\,|x+\xi|}{|x-y|\,|y+\xi|} - \frac{2}{|x-y|}\ln\frac{|x-y|}{|y+\xi|}\bigg)\bigg]_{-\xi}
\\ \notag
&\hspace{20mm} + \big(2-2L\big)\delta(x-y)
\\ \label{eq: PQQ}
&\hspace{12mm} + \begin{cases} \big(L+1+2\delta^{a3}\big)\bigg(\dfrac{|x-y|}{2(y^2-\xi^2)} - \dfrac{|x-\xi|}{4\xi(y-\xi)} + \dfrac{|x+\xi|}{4\xi(y+\xi)}\bigg), & X=V,A,\\[3mm] 0, & X=T. \end{cases}\Bigg\}\, .
\end{align}
The quark-in-gluon pseudo-GPD matching kernel reads
\begin{align} \notag
P_{QG}^{V,a} &= -\frac{\alpha_s T_F}{2\pi}\Bigg\{ L\bigg[\frac{{\rm sgn}(x-y)}{2(y^2-\xi^2)} + \frac{x\,|x-y|}{(y^2-\xi^2)^2}
 + \frac{(2y-3\xi)|x-\xi|}{4\xi^2(y-\xi)^2} + \frac{(2y+3\xi)|x+\xi|}{4\xi^2(y+\xi)^2}
\\ \notag
&\hspace{35mm} + \frac{(y-2\xi)(x-\xi)|x-\xi|}{4\xi^3(y-\xi)^2} - \frac{(y+2\xi)(x+\xi)|x+\xi|}{4\xi^3(y+\xi)^2}\bigg]
\\ \notag
&\hspace{20mm} + \delta^{a3}\bigg[\frac{(x-y)|x-y|}{(y^2-\xi^2)^2} + \frac{|x-\xi|}{2\xi^2(y-\xi)} + \frac{|x+\xi|}{2\xi^2(y+\xi)}
\\ \label{eq: PQGV}
&\hspace{35mm} + \frac{(y-2\xi)(x-\xi)|x-\xi|}{4\xi^3(y-\xi)^2} - \frac{(y+2\xi)(x+\xi)|x+\xi|}{4\xi^3(y+\xi)^2}\bigg]\Bigg\},
\\\label{eq: PQGA}
P_{QG}^{A,a} &= \frac{\alpha_s T_F}{2\pi}\, L\bigg[\frac{{\rm sgn}(x-y)}{2(y^2-\xi^2)} + \frac{y\,|x-y|}{(y^2-\xi^2)^2}
- \frac{|x-\xi|}{4\xi(y-\xi)^2} + \frac{|x+\xi|}{4\xi(y+\xi)^2}\bigg],
\end{align}
and $P_{QG}^{T,a} = 0$. The gluon-in-gluon pseudo-GPD matching kernel reads
\begin{align} \notag
P_{GG}^{X,ab} &= \delta(x-y) + \frac{\alpha_s C_A}{2\pi}\Bigg\{ \bigg[\theta\big((x-\xi)(y-x)\big)\bigg(\frac{L\,(x-\xi)^2}{|x-y|\,(y-\xi)^2}
 - \frac{2|x-\xi|}{|x-y|\,|y-\xi|}
\\ \notag
&\hspace{30mm} - \frac{2}{|x-y|}\ln\frac{|x-y|}{|y-\xi|} + \delta^{a3}\Big(\frac{|x-\xi|}{|x-y|\,|y-\xi|} + \frac{|x-\xi|}{(y-\xi)^2}\Big)\bigg)\bigg]_{\xi}
\\ \notag
&\hspace{20mm} + \bigg[\theta\big((x+\xi)(y-x)\big)\bigg(\frac{L\,(x+\xi)^2}{|x-y|\,(y+\xi)^2}
 - \frac{2|x+\xi|}{|x-y|\,|y+\xi|}
\\ \notag
&\hspace{30mm} - \frac{2}{|x-y|}\ln\frac{|x-y|}{|y+\xi|} + \delta^{b3}\Big(\frac{|x+\xi|}{|x-y|\,|y+\xi|} + \frac{|x+\xi|}{(y+\xi)^2}\Big)\bigg)\bigg]_{-\xi}
\\ \label{eq: PGG}
&\hspace{20mm} + \Big(2-2L-\frac{L}{2}\big(\delta^{a3}+\delta^{b3}\big)\Big)\delta(x-y) + \widehat P_{GG}^{X,ab}\Bigg\},
\end{align}
where the polynomial part of $C_{GG}^{X,ab}$ gives
\begin{align} \notag
\widehat P_{GG}^{V,ab} &= \frac{(2L+3)\,|x-y|}{y^2-\xi^2} - \frac{(2L+3)\,y\,(y-x)|x-y|}{(y^2-\xi^2)^2} + \frac{(3L+5+\delta^{ab})\,|x-y|^3}{3(y^2-\xi^2)^2}
\\ \notag
&\quad - \frac{(2L+3)(x-\xi)|x-\xi|}{4\xi(y-\xi)^2} + \frac{(2L+3)(x+\xi)|x+\xi|}{4\xi(y+\xi)^2}
\\ \notag
&\quad + \frac{(3L+5+\delta^{ab})(x-\xi)|x-\xi|}{4\xi^2(y-\xi)} + \frac{(3L+5+\delta^{ab})(x+\xi)|x+\xi|}{4\xi^2(y+\xi)}
\\ \notag
&\quad + \frac{(3L+5+\delta^{ab})(y-2\xi)|x-\xi|^3}{12\xi^3(y-\xi)^2} - \frac{(3L+5+\delta^{ab})(y+2\xi)|x+\xi|^3}{12\xi^3(y+\xi)^2},
\\ \notag
\widehat P_{GG}^{A,ab} &= \big(1+2L\big)\bigg[\frac{|x-y|}{y^2-\xi^2} - \frac{y\,(y-x)|x-y|}{(y^2-\xi^2)^2} - \frac{(x-\xi)|x-\xi|}{4\xi(y-\xi)^2} + \frac{(x+\xi)|x+\xi|}{4\xi(y+\xi)^2}\bigg],
\\ \notag
\widehat P_{GG}^{T,ab} &= \frac{|x-y|}{y^2-\xi^2} - \frac{y\,(y-x)|x-y|}{(y^2-\xi^2)^2} + \frac{|x-y|^3}{3(y^2-\xi^2)^2}
\\ \notag
&\quad + \frac{(y-2\xi)(x-\xi)|x-\xi|}{4\xi^2(y-\xi)^2} + \frac{(y+2\xi)(x+\xi)|x+\xi|}{4\xi^2(y+\xi)^2}
\\ \notag
&\quad + \frac{(y-2\xi)|x-\xi|^3}{12\xi^3(y-\xi)^2} - \frac{(y+2\xi)|x+\xi|^3}{12\xi^3(y+\xi)^2}
\\ \notag
&\quad + \delta^{a3}\bigg[\frac{(y-x)|x-y|}{(y-\xi)^2(y+\xi)} - \frac{|x-y|^3}{3(y^2-\xi^2)^2} - \frac{|x-\xi|}{\xi(y-\xi)} - \frac{(y-2\xi)(x-\xi)|x-\xi|}{2\xi^2(y-\xi)^2}
\\ \notag
&\hspace{15mm} - \frac{(y-2\xi)|x-\xi|^3}{12\xi^3(y-\xi)^2} + \frac{(y+2\xi)|x+\xi|^3}{12\xi^3(y+\xi)^2}\bigg]
\\ \notag
&\quad + \delta^{b3}\bigg[\frac{(y-x)|x-y|}{(y+\xi)^2(y-\xi)} - \frac{|x-y|^3}{3(y^2-\xi^2)^2} + \frac{|x+\xi|}{\xi(y+\xi)} - \frac{(y+2\xi)(x+\xi)|x+\xi|}{2\xi^2(y+\xi)^2}
\\ \label{eq: PGGpoly}
&\hspace{15mm} + \frac{(y+2\xi)|x+\xi|^3}{12\xi^3(y+\xi)^2} - \frac{(y-2\xi)|x-\xi|^3}{12\xi^3(y-\xi)^2}\bigg].
\end{align}
The gluon-in-quark pseudo-GPD matching kernel reads
\begin{align} \notag
P_{GQ}^{V,ab} &= -\frac{\alpha_s C_F}{\pi}\bigg\{ \big(L+2+\delta^{ab}\big)\bigg(\frac{(x-y)|x-y|}{2(y^2-\xi^2)} - \frac{(x-\xi)|x-\xi|}{4\xi(y-\xi)} + \frac{(x+\xi)|x+\xi|}{4\xi(y+\xi)}\bigg)
\\ \notag
&\hspace{20mm} - \delta^{a3}\,\frac{|x-\xi|-|x-y|}{y-\xi} - \delta^{b3}\,\frac{|x+\xi|-|x-y|}{y+\xi} + \frac{L+1}{2}\,{\rm sgn}(x-y)\bigg\},
\\ \notag
P_{GQ}^{A,ab} &= -\frac{\alpha_s C_F}{\pi}\bigg\{ \big(L-\delta^{ab}\big)\bigg(\frac{(x-y)|x-y|}{2(y^2-\xi^2)} - \frac{(x-\xi)|x-\xi|}{4\xi(y-\xi)} + \frac{(x+\xi)|x+\xi|}{4\xi(y+\xi)}\bigg)
\\ \label{eq: PGQ}
&\hspace{20mm} + \delta^{a3}\,\frac{|x-\xi|-|x-y|}{y-\xi} + \delta^{b3}\,\frac{|x+\xi|-|x-y|}{y+\xi} - \frac{L}{2}\,{\rm sgn}(x-y)\bigg\},
\end{align}
and $P_{GQ}^{T,ab} = 0$. For $[\m G^{0303}]_{\ms} = \frac12[\m G^{ijij}]_{\ms}$, eq.~\eqref{eq: res 0303} gives
\begin{align} \notag
P_{GG}^{0303} &= \frac{\alpha_s C_A}{\pi}\bigg\{\frac{|x-y|}{2(y^2-\xi^2)} - \frac{y\,(y-x)|x-y|}{2(y^2-\xi^2)^2} + \frac{|x-y|^3}{3(y^2-\xi^2)^2}
\\ \notag
&\hspace{20mm} + \frac{(2y-3\xi)(x-\xi)|x-\xi|}{8\xi^2(y-\xi)^2} + \frac{(2y+3\xi)(x+\xi)|x+\xi|}{8\xi^2(y+\xi)^2}
\\ \notag
&\hspace{20mm} + \frac{(y-2\xi)|x-\xi|^3}{12\xi^3(y-\xi)^2} - \frac{(y+2\xi)|x+\xi|^3}{12\xi^3(y+\xi)^2}\bigg\},
\\ \label{eq: P0303}
P_{GQ}^{0303} &= -\frac{\alpha_s C_F}{\pi}\bigg\{\frac{(x-y)|x-y|}{2(y^2-\xi^2)} - \frac{(x-\xi)|x-\xi|}{4\xi(y-\xi)} + \frac{(x+\xi)|x+\xi|}{4\xi(y+\xi)}\bigg\}.
\end{align}
For $i\epsilon_{\perp ij}[\m G^{03ij}]_{\ms}$, eq.~\eqref{eq: res 03ij} gives
\begin{align} \notag
P_{GG}^{03ij} &= \frac{\alpha_s C_A}{\pi}\bigg\{\frac{|x-y|}{y^2-\xi^2} - \frac{y\,(y-x)|x-y|}{(y^2-\xi^2)^2} - \frac{(x-\xi)|x-\xi|}{4\xi(y-\xi)^2} + \frac{(x+\xi)|x+\xi|}{4\xi(y+\xi)^2}\bigg\},
\\ \label{eq: P03ij}
P_{GQ}^{03ij} &= -\frac{2\alpha_s C_F}{\pi}\bigg\{\frac{(x-y)|x-y|}{2(y^2-\xi^2)} - \frac{(x-\xi)|x-\xi|}{4\xi(y-\xi)} + \frac{(x+\xi)|x+\xi|}{4\xi(y+\xi)}\bigg\},
\end{align}
multiplying $\f F_G^A$ and $\f F_Q^A$, respectively.

Since $\chi(\alpha,\beta)$ defined in eq.~\eqref{def:chi} is a convex combination of $y$, $\xi$ and $-\xi$, the kernels $P_{QQ}$, $P_{QG}$ and $P_{GG}$ vanish for $|x| > \max(|y|,|\xi|)$. This does not hold for $P_{GQ}$. There ${\rm sgn}(x-\chi) = {\rm sgn}(x)$ on the whole $\alpha,\beta$ integration domain, so that
\begin{align} \label{eq: PGQ tail}
P_{GQ}(x,y;\xi,L) = -{\rm sgn}(x) \int_0^1 d\alpha \int_0^{\bar\alpha} d\beta\, C_{GQ}(\alpha,\beta;L), \qquad |x| > \max(|y|,|\xi|),
\end{align}
which is independent of $y$. In the convolution with $\f F_Q^V$, which is odd in $y$, this tail integrates to zero. In the axial-vector case it does not, since $\f F_Q^A$ is even in $y$: for $|x|>1$ the gluon helicity pseudo-GPDs receive the contribution $-{\rm sgn}(x)\,\frac{\alpha_sC_F}{\pi}\big(\delta^{a3}+\delta^{b3}-\frac12\delta^{ab}\big)\int_{-1}^1dy\,\f F_Q^A(y,\xi,t;\mu)$, and $-{\rm sgn}(x)\,\frac{\alpha_sC_F}{\pi}\int_{-1}^1dy\,\f F_Q^A(y,\xi,t;\mu)$ for the projection in eq.~\eqref{eq: res 03ij}. The apparent singularities in the explicit expressions for the matching coefficients of the pseudo-GPDs at $\xi\to0$ and $y\to\pm\xi$ cancel, but the limits have to be taken in the sense of distributions. At $\xi=0$ the edge $\alpha+\beta=1$ of the integration domain is mapped onto $x=0$, and $P_{QG}$ acquires the endpoint term
\begin{align} \label{eq: PQG endpoint}
\frac{\delta(x)}{2y}\int_0^1 d\alpha\, C_{QG}(\alpha,\bar \alpha;L) = -\frac{\alpha_s T_F}{3\pi y}\,\big(L+\delta^{a3}\big)\,\delta(x) \qquad (X=V),
\end{align}
which is missed by the pointwise limit $\xi\to0$ of eq.~\eqref{eq: PQGV}. For $X=A$ there is no such term, since $C_{QG}^{A,a}$ vanishes at $\alpha+\beta=1$. The symmetry $C(\alpha,\beta)=C(\beta,\alpha)$ of the position-space kernels becomes invariance under $\xi\to-\xi$, together with $a\leftrightarrow b$ for the gluon kernels.

\subsection{Result for the matching kernels for quasi-GPDs} \label{sec: quasi}

Writing out eq. \eqref{eq: quasi fact} explicitly, we obtain for the quark and gluon operators
\begin{align} \notag
\frak W_Q^{(\gamma^a)}(x,\xi, t, v \cdot P, \mu) &= \int_{-1}^1 dy \, \big( W_{QQ}^{V,a}(x,y;\xi,\tilde L)  \f F_q^{(\s n)}(y,\xi,t, \mu)
\\ \notag
&\hspace{25mm} + W_{QG}^{V,a}(x,y;\xi,\tilde L) \, \f F_G^V(y,\xi,t, \mu) \big),
\\ \notag
\frak W_Q^{(\gamma^a \gamma_5)}(x,\xi, t, v \cdot P, \mu) &= \int_{-1}^1 dy \, \big( W_{QQ}^{A,a} (x,y;\xi,\tilde L) \, \f F_q^{(\s n \gamma_5)}(y,\xi,t, \mu)
\\ \notag
&\hspace{25mm} + W_{QG}^{A,a}(x,y;\xi,\tilde L) \, \f F_G^{A}(y,\xi,t, \mu) \big),
\\ \notag
\frak W_Q^{(\gamma^a\gamma_{\perp}^{\rho})}(x,\xi, t, v \cdot P, \mu) &= \int_{-1}^1 dy\, W_{QQ}^{T,a}(x,y;\xi,\tilde L)\, \f F_q^{(\s n \gamma_{\perp}^{\rho})}(y,\xi,t, \mu),
\\ \notag
g_{\perp ij}\, \frak W_G^{aibj}(x,\xi, t, v \cdot P, \mu) &= \int_{-1}^1 dy \,  \big( W_{GG}^{V,ab}(x,y;\xi,\tilde L)\, \f F_G^{V}(y,\xi,t,\mu)
\\ \notag
&\hspace{25mm} + W_{GQ}^{V,ab}(x,y;\xi,\tilde L)\, \f F_Q^{V}(y,\xi,t,\mu) \big),
\\ \notag
i\epsilon_{\perp ij}\, \frak W_G^{aibj}(x,\xi, t, v \cdot P, \mu) &=  \int_{-1}^1 dy \, \big( W_{GG}^{A,ab}(x,y;\xi,\tilde L)\, \f F_G^{A}(y,\xi,t,\mu)
\\ \notag
&\hspace{25mm} + W_{GQ}^{A,ab}(x,y;\xi,\tilde L)\, \f F_Q^{A}(y,\xi,t,\mu) \big),
\\ \notag
i\epsilon_{\perp ij}\, \frak W_G^{03ij}(x,\xi, t, v \cdot P, \mu) &= \int_{-1}^1 dy \, \big( W_{GG}^{03ij}(x,y;\xi)\, \f F_G^{A}(y,\xi,t,\mu)
\\ \notag
&\hspace{25mm} + W_{GQ}^{03ij}(x,y;\xi)\, \f F_Q^{A}(y,\xi,t,\mu) \big),
\\
\tau_{\perp ij}^{\rho\sigma}\, \frak W_G^{aibj}(x,\xi, t, v \cdot P, \mu) &=  \int_{-1}^1 dy \,  W_{GG}^{T,ab}(x,y;\xi,\tilde L)\, \f F_G^{T,\rho \sigma}(y,\xi,t,\mu).
\end{align}
The quasi-GPD matching kernels $W$ are obtained from the position-space kernels $C$ as
\begin{align} \notag
W_{QQ}(x,y; \xi, \tilde L) &= \int_0^1 d\alpha\, \int_0^{\bar \alpha} d\beta \int_{-\infty}^{\infty}\frac{d\omega}{2\pi}\, e^{i\omega(x-\chi(\alpha,\beta))}\, C_{QQ}\left(\alpha,\beta;\tilde L + \ln\frac{4e^{-2\gamma_E }}{\omega^2}\right),
\\ \notag
W_{QG}(x,y; \xi, \tilde L) &= \frac{i}{2}\, \int_0^1 d\alpha\, \int_0^{\bar \alpha} d\beta \int_{-\infty}^{\infty}\frac{d\omega}{2\pi}\, \omega\, e^{i\omega(x-\chi(\alpha,\beta))}\, C_{QG}\left(\alpha,\beta;\tilde L + \ln\frac{4e^{-2\gamma_E }}{\omega^2}\right),
\\ \notag
W_{GG}(x,y; \xi, \tilde L) &= \int_0^1 d\alpha\, \int_0^{\bar \alpha} d\beta \int_{-\infty}^{\infty}\frac{d\omega}{2\pi}\, e^{i\omega(x-\chi(\alpha,\beta))}\, C_{GG}\left(\alpha,\beta;\tilde L + \ln\frac{4e^{-2\gamma_E }}{\omega^2}\right),
\\ \label{eq: CtoW}
W_{GQ}(x,y; \xi, \tilde L) &= \int_0^1 d\alpha\, \int_0^{\bar \alpha} d\beta \int_{-\infty}^{\infty} \frac{d\omega}{2\pi}\, e^{i\omega(x-\chi(\alpha,\beta))}\, \frac{2i}{\omega}\, C_{GQ}\left(\alpha,\beta;\tilde L + \ln\frac{4e^{-2\gamma_E }}{\omega^2}\right),
\end{align}
where $1/\omega$ is understood as a principal value. The logarithm is Fourier transformed into
\begin{align} \label{eq: D}
\int_{-\infty}^{\infty}\frac{d\omega}{2\pi}\, e^{i\omega t}\Big(\tilde L + \ln\frac{4e^{-2\gamma_E}}{\omega^2}\Big) = \mathcal D(t),
\end{align}
which is $1/|t|$ with the plus prescription applied for $|t| < \mu/(2v\cdot P)$,
\begin{align} \label{eq: D action}
\int_{-\infty}^{\infty} dy\, \mathcal D(x-y)\, F(y) = \int_{|x-y|<\frac{\mu}{2v\cdot P}} dy\, \frac{F(y)-F(x)}{|x-y|} + \int_{|x-y|>\frac{\mu}{2v\cdot P}} dy\, \frac{F(y)}{|x-y|}.
\end{align}
Accordingly, a term $L\,\delta(x-y)$ of the pseudo-GPD kernels becomes $\mathcal D(x-y)$. In the term $[g_1(\alpha)]_+\delta(\beta)$, the logarithmic part $L\,\delta(x-\bar\alpha y-\alpha\xi)$ of the pseudo-GPD case is replaced by $\mathcal D(x-\bar\alpha y-\alpha\xi)$. The resulting functions of $x$ and $y$ no longer vanish outside the interval between $\xi$ and $y$, but the subtraction is still that of eq.~\eqref{eq: plus x0}. A change of variable for $y$ as $y-\xi\to(y-\xi)/\bar\alpha$ maps $\mathcal D(x-\bar\alpha y-\alpha\xi)$ onto $\mathcal D(x-y)$ and leaves $dy\,(x-\xi)/(y-\xi)$ invariant. Hence $\int dy\, \mathcal D(x-\bar\alpha y-\alpha\xi)\,(x-\xi)/(y-\xi)$ does not depend on $\alpha$, which is the property of the weight used in the pseudo-GPD case. The same holds for $[g_2(\beta)]_+\delta(\alpha)$ with $\xi\to-\xi$. The matching kernels for the quasi-GPDs can therefore be obtained straightforwardly from their pseudo counterparts. The quark-in-quark quasi-GPD matching kernel reads
\begin{align} \notag
W_{QQ}^{X,a} &= \delta(x-y) + \frac{\alpha_s C_F}{2\pi}\Bigg\{ \bigg[\theta\big((x-\xi)(y-x)\big)\bigg(\frac{|x-\xi|}{|x-y|\,|y-\xi|}
\\ \notag
&\hspace{30mm} \times\ln\frac{4(v\cdot P)^2|x-y|\,|x-\xi|}{\mu^2} + \frac{1}{|y-\xi|}\bigg)
\\ \notag
&\hspace{20mm} + \theta\big((x-\xi)(x-y)\big)\bigg(\frac{1}{|x-y|}
\\ \notag
&\hspace{30mm} - {\rm sgn}\big((x-y)(y-\xi)\big)\frac{|x-\xi|}{|x-y|\,|y-\xi|}\ln\frac{|x-\xi|}{|x-y|}\bigg)\bigg]_{\xi}
\\ \notag
&\hspace{20mm} + \bigg[\theta\big((x+\xi)(y-x)\big)\bigg(\frac{|x+\xi|}{|x-y|\,|y+\xi|}
\\ \notag
&\hspace{30mm} \times\ln\frac{4(v\cdot P)^2|x-y|\,|x+\xi|}{\mu^2} + \frac{1}{|y+\xi|}\bigg)
\\ \notag
&\hspace{20mm} + \theta\big((x+\xi)(x-y)\big)\bigg(\frac{1}{|x-y|}
\\ \notag
&\hspace{30mm} - {\rm sgn}\big((x-y)(y+\xi)\big)\frac{|x+\xi|}{|x-y|\,|y+\xi|}\ln\frac{|x+\xi|}{|x-y|}\bigg)\bigg]_{-\xi}
\\ \label{eq: WQQ}
&\hspace{20mm} + 2\,\delta(x-y) - 2\,\mathcal D(x-y) + \widehat W_{QQ}^{X,a}\Bigg\},
\end{align}
where the polynomial part of $C_{QQ}^{X,a}$ gives $\widehat W_{QQ}^{T,a} = 0$ and
\begin{align} \notag
\widehat W_{QQ}^{V,a} = \widehat W_{QQ}^{A,a} &= \frac{|x-y|}{y^2-\xi^2}\Big(\ln\frac{2v\cdot P\,|x-y|}{\mu} - \frac12 + \delta^{a3}\Big)
\\ \notag
&\quad - \frac{|x-\xi|}{2\xi(y-\xi)}\Big(\ln\frac{2v\cdot P\,|x-\xi|}{\mu} - \frac12 + \delta^{a3}\Big)
\\ \label{eq: WQQpoly}
&\quad + \frac{|x+\xi|}{2\xi(y+\xi)}\Big(\ln\frac{2v\cdot P\,|x+\xi|}{\mu} - \frac12 + \delta^{a3}\Big).
\end{align}
The quark-in-gluon quasi-GPD matching kernel reads
\begin{align} \notag
W_{QG}^{V,a} &= -\frac{\alpha_s T_F}{2\pi}\Bigg\{ \frac{{\rm sgn}(x-y)}{y^2-\xi^2}\ln\frac{2v\cdot P\,|x-y|}{\mu}
 + \frac{|x-y|}{(y^2-\xi^2)^2}\Big(2x\ln\frac{2v\cdot P\,|x-y|}{\mu} - 3x + y\Big)
\\ \notag
&\hspace{20mm} + \frac{(2y-3\xi)|x-\xi|}{2\xi^2(y-\xi)^2}\Big(\ln\frac{2v\cdot P\,|x-\xi|}{\mu} - 1\Big)
\\ \notag
&\hspace{20mm} + \frac{(2y+3\xi)|x+\xi|}{2\xi^2(y+\xi)^2}\Big(\ln\frac{2v\cdot P\,|x+\xi|}{\mu} - 1\Big)
\\ \notag
&\hspace{20mm} + \frac{(y-2\xi)(x-\xi)|x-\xi|}{2\xi^3(y-\xi)^2}\Big(\ln\frac{2v\cdot P\,|x-\xi|}{\mu} - \frac32\Big)
\\ \notag
&\hspace{20mm} - \frac{(y+2\xi)(x+\xi)|x+\xi|}{2\xi^3(y+\xi)^2}\Big(\ln\frac{2v\cdot P\,|x+\xi|}{\mu} - \frac32\Big)
\\ \notag
&\hspace{20mm} + \delta^{a3}\bigg[\frac{(x-y)|x-y|}{(y^2-\xi^2)^2} + \frac{|x-\xi|}{2\xi^2(y-\xi)} + \frac{|x+\xi|}{2\xi^2(y+\xi)}
\\ \notag
&\hspace{35mm} + \frac{(y-2\xi)(x-\xi)|x-\xi|}{4\xi^3(y-\xi)^2} - \frac{(y+2\xi)(x+\xi)|x+\xi|}{4\xi^3(y+\xi)^2}\bigg]\Bigg\},
\\ \notag
W_{QG}^{A,a} &= \frac{\alpha_s T_F}{2\pi}\Bigg\{ \frac{{\rm sgn}(x-y)}{y^2-\xi^2}\ln\frac{2v\cdot P\,|x-y|}{\mu}
 + \frac{2y\,|x-y|}{(y^2-\xi^2)^2}\Big(\ln\frac{2v\cdot P\,|x-y|}{\mu} - 1\Big)
\\ \notag
&\hspace{20mm} - \frac{|x-\xi|}{2\xi(y-\xi)^2}\Big(\ln\frac{2v\cdot P\,|x-\xi|}{\mu} - 1\Big)
\\ \label{eq: WQG}
&\hspace{20mm} + \frac{|x+\xi|}{2\xi(y+\xi)^2}\Big(\ln\frac{2v\cdot P\,|x+\xi|}{\mu} - 1\Big)\Bigg\},
\end{align}
and $W_{QG}^{T,a} = 0$. The gluon-in-gluon quasi-GPD matching kernel reads
\begin{align} \notag
W_{GG}^{X,ab} &= \delta(x-y) + \frac{\alpha_s C_A}{2\pi}\Bigg\{ \bigg[\theta\big((x-\xi)(y-x)\big)\bigg(\frac{(x-\xi)^2}{|x-y|\,(y-\xi)^2}
\\ \notag
&\hspace{20mm} \times\ln\frac{4(v\cdot P)^2|x-y|\,|x-\xi|}{\mu^2} - \frac{1}{2|x-y|} + \frac{3}{|y-\xi|} - \frac{2|x-y|}{(y-\xi)^2}
\\ \notag
&\hspace{20mm} + \delta^{a3}\Big(\frac{|x-\xi|}{|x-y|\,|y-\xi|} + \frac{|x-\xi|}{(y-\xi)^2}\Big)\bigg)
\\ \notag
&\hspace{20mm} + \theta\big((x-\xi)(x-y)\big)\bigg(\frac{3}{2|x-y|} + \frac{{\rm sgn}\big((x-y)(y-\xi)\big)}{|y-\xi|}
\\ \notag
&\hspace{30mm} - \frac{(x-\xi)^2}{|x-y|\,(y-\xi)^2}\ln\frac{|x-\xi|}{|x-y|}\bigg)\bigg]_{\xi}
\\ \notag
&\hspace{20mm} + \bigg[\theta\big((x+\xi)(y-x)\big)\bigg(\frac{(x+\xi)^2}{|x-y|\,(y+\xi)^2}\ln\frac{4(v\cdot P)^2|x-y|\,|x+\xi|}{\mu^2}
\\ \notag
&\hspace{20mm}  - \frac{1}{2|x-y|} + \frac{3}{|y+\xi|} - \frac{2|x-y|}{(y+\xi)^2}
 + \delta^{b3}\Big(\frac{|x+\xi|}{|x-y|\,|y+\xi|} + \frac{|x+\xi|}{(y+\xi)^2}\Big)\bigg)
\\ \notag
&\hspace{20mm} + \theta\big((x+\xi)(x-y)\big)\bigg(\frac{3}{2|x-y|} + \frac{{\rm sgn}\big((x-y)(y+\xi)\big)}{|y+\xi|}
\\ \notag
&\hspace{30mm} - \frac{(x+\xi)^2}{|x-y|\,(y+\xi)^2}\ln\frac{|x+\xi|}{|x-y|}\bigg)\bigg]_{-\xi}
\\ \label{eq: WGG}
&\hspace{20mm} + 2\,\delta(x-y) - \Big(2+\frac{\delta^{a3}+\delta^{b3}}{2}\Big)\mathcal D(x-y) + \widehat W_{GG}^{X,ab}\Bigg\},
\end{align}
where the polynomial part of $C_{GG}^{X,ab}$ gives
\begin{align} \notag
\widehat W_{GG}^{V,ab} &= \frac{|x-y|}{y^2-\xi^2}\Big(4\ln\frac{2v\cdot P\,|x-y|}{\mu} - 1\Big) - \frac{y\,(y-x)|x-y|}{(y^2-\xi^2)^2}\Big(4\ln\frac{2v\cdot P\,|x-y|}{\mu} - 3\Big)
\\ \notag
&\quad + \frac{|x-y|^3}{(y^2-\xi^2)^2}\Big(2\ln\frac{2v\cdot P\,|x-y|}{\mu} - 2 + \frac{\delta^{ab}}{3}\Big)
\\ \notag
&\quad - \frac{(x-\xi)|x-\xi|}{\xi(y-\xi)^2}\Big(\ln\frac{2v\cdot P\,|x-\xi|}{\mu} - \frac34\Big) + \frac{(x+\xi)|x+\xi|}{\xi(y+\xi)^2}\Big(\ln\frac{2v\cdot P\,|x+\xi|}{\mu} - \frac34\Big)
\\ \notag
&\quad + \frac{(x-\xi)|x-\xi|}{\xi^2(y-\xi)}\Big(\frac32\ln\frac{2v\cdot P\,|x-\xi|}{\mu} - 1 + \frac{\delta^{ab}}{4}\Big)
\\ \notag
&\quad + \frac{(x+\xi)|x+\xi|}{\xi^2(y+\xi)}\Big(\frac32\ln\frac{2v\cdot P\,|x+\xi|}{\mu} - 1 + \frac{\delta^{ab}}{4}\Big)
\\ \notag
&\quad + \frac{(y-2\xi)|x-\xi|^3}{\xi^3(y-\xi)^2}\Big(\frac12\ln\frac{2v\cdot P\,|x-\xi|}{\mu} - \frac12 + \frac{\delta^{ab}}{12}\Big)
\\ \notag
&\quad - \frac{(y+2\xi)|x+\xi|^3}{\xi^3(y+\xi)^2}\Big(\frac12\ln\frac{2v\cdot P\,|x+\xi|}{\mu} - \frac12 + \frac{\delta^{ab}}{12}\Big),
\\ \notag
\widehat W_{GG}^{A,ab} &= \frac{|x-y|}{y^2-\xi^2}\Big(4\ln\frac{2v\cdot P\,|x-y|}{\mu} - 3\Big) - \frac{y\,(y-x)|x-y|}{(y^2-\xi^2)^2}\Big(4\ln\frac{2v\cdot P\,|x-y|}{\mu} - 5\Big)
\\ \notag
&\quad - \frac{(x-\xi)|x-\xi|}{\xi(y-\xi)^2}\Big(\ln\frac{2v\cdot P\,|x-\xi|}{\mu} - \frac54\Big) + \frac{(x+\xi)|x+\xi|}{\xi(y+\xi)^2}\Big(\ln\frac{2v\cdot P\,|x+\xi|}{\mu} - \frac54\Big),
\\ \label{eq: WGGpoly}
\widehat W_{GG}^{T,ab} &= \widehat P_{GG}^{T,ab} \quad \text{of eq.~\eqref{eq: PGGpoly}}.
\end{align}
The gluon-in-quark quasi-GPD matching kernel reads
\begin{align} \notag
W_{GQ}^{V,ab} &= -\frac{\alpha_s C_F}{\pi}\bigg\{ \frac{(x-y)|x-y|}{y^2-\xi^2}\Big(\ln\frac{2v\cdot P\,|x-y|}{\mu} - \frac12 + \frac{\delta^{ab}}{2}\Big)
\\ \notag
&\hspace{20mm} - \frac{(x-\xi)|x-\xi|}{2\xi(y-\xi)}\Big(\ln\frac{2v\cdot P\,|x-\xi|}{\mu} - \frac12 + \frac{\delta^{ab}}{2}\Big)
\\ \notag
&\hspace{20mm} + \frac{(x+\xi)|x+\xi|}{2\xi(y+\xi)}\Big(\ln\frac{2v\cdot P\,|x+\xi|}{\mu} - \frac12 + \frac{\delta^{ab}}{2}\Big)
\\ \notag
&\hspace{20mm} - \delta^{a3}\,\frac{|x-\xi|-|x-y|}{y-\xi} - \delta^{b3}\,\frac{|x+\xi|-|x-y|}{y+\xi}
\\ \notag
&\hspace{20mm} + {\rm sgn}(x-y)\Big(\ln\frac{2v\cdot P\,|x-y|}{\mu} + \frac12\Big)\bigg\},
\\ \notag
W_{GQ}^{A,ab} &= -\frac{\alpha_s C_F}{\pi}\bigg\{ \frac{(x-y)|x-y|}{y^2-\xi^2}\Big(\ln\frac{2v\cdot P\,|x-y|}{\mu} - \frac32 - \frac{\delta^{ab}}{2}\Big)
\\ \notag
&\hspace{20mm} - \frac{(x-\xi)|x-\xi|}{2\xi(y-\xi)}\Big(\ln\frac{2v\cdot P\,|x-\xi|}{\mu} - \frac32 - \frac{\delta^{ab}}{2}\Big)
\\ \notag
&\hspace{20mm} + \frac{(x+\xi)|x+\xi|}{2\xi(y+\xi)}\Big(\ln\frac{2v\cdot P\,|x+\xi|}{\mu} - \frac32 - \frac{\delta^{ab}}{2}\Big)
\\ \notag
&\hspace{20mm} + \delta^{a3}\,\frac{|x-\xi|-|x-y|}{y-\xi} + \delta^{b3}\,\frac{|x+\xi|-|x-y|}{y+\xi}
\\ \label{eq: WGQ}
&\hspace{20mm} - {\rm sgn}(x-y)\ln\frac{2v\cdot P\,|x-y|}{\mu}\bigg\},
\end{align}
and $W_{GQ}^{T,ab} = 0$. Since eqs.~\eqref{eq: res 0303} and \eqref{eq: res 03ij} contain no logarithms, $W_{GG}^{0303} = P_{GG}^{0303}$, $W_{GQ}^{0303} = P_{GQ}^{0303}$, $W_{GG}^{03ij} = P_{GG}^{03ij}$ and $W_{GQ}^{03ij} = P_{GQ}^{03ij}$, with the pseudo-GPD kernels given in eqs.~\eqref{eq: P0303} and \eqref{eq: P03ij}.
As for the pseudo-GPDs, at $\xi=0$ the edge $\alpha+\beta=1$ of the integration domain is mapped onto $x=0$, and $W_{QG}^{V,a}$ acquires the endpoint term appearing in eq.~\eqref{eq: WQG fwd}, 
\begin{align} \notag
&\frac{1}{2y}\int_{-\infty}^{\infty}\frac{d\omega}{2\pi}\,e^{i\omega x}\int_0^1 d\alpha\, C_{QG}^{V,a}\Big(\alpha,\bar \alpha;\tilde L+\ln\frac{4e^{-2\gamma_E}}{\omega^2}\Big)
\\ \label{eq: WQG endpoint}
&\qquad = -\frac{\alpha_s T_F}{3\pi y}\,\frac{d}{dx}\bigg[{\rm sgn}(x)\Big(\ln\frac{2v\cdot P\,|x|}{\mu}+\frac{\delta^{a3}}{2}\Big)\bigg],
\end{align}
with the derivative taken in the sense of distributions. For $x\neq0$ it equals $-\alpha_sT_F/(3\pi y|x|)$, which is all that the pointwise limit $\xi\to0$ of eq.~\eqref{eq: WQG} retains; since $1/|x|$ is not integrable at $x=0$, the term has to be kept in the form of eq.~\eqref{eq: WQG endpoint}, which can be equivalently written as $-\frac{\alpha_s T_F}{3\pi y}[{\cal D}(x)+\delta^{a3}\delta(x)]$ using integration-by-parts over $\int dx$ and the definition of distribution ${\cal D}(x)$. For $X=A$ there is again no such term.

\section{Conclusions} \label{sec: conclusions}

We have computed the one-loop matching kernels that relate off-forward matrix elements of the space-like separated quark and gluon operators $\m Q^{(\Gamma)}$ and $\m G^{\mu\nu\alpha\beta}$ to leading-twist light-cone GPDs, with all Lorentz indices kept open. In position space, we have given the coefficient functions $C$ for all projections that match onto leading-twist light-ray operators: the vector, axial-vector and transversity quark operators; the three transverse projections of the gluon operator with one longitudinal and one transverse index on each field strength, including quark--gluon mixing; and the components $\m G^{0303}$, $\m G^{ijij}$ and $i\epsilon_{\perp ij}\m G^{03ij}$, which are of higher twist at tree level but acquire a leading-twist part at one loop. For the quark operators the dependence on the longitudinal index is confined to finite, logarithm-free terms. For the gluon operators the only logarithmic dependence on the longitudinal indices is a local term, which reflects the different renormalization of field-strength components along and perpendicular to the Wilson line. The coefficient functions satisfy the symmetry constraints from charge conjugation and Bose symmetry, and their logarithmic dependence is consistent with the renormalization of both the space-like and the light-ray operators.

From the position-space coefficient functions we have derived the matching kernels for pseudo- and quasi-GPDs in closed form. The expressions hold for all values of $x$, $y$ and $\xi$, so that the DGLAP and ERBL regions are covered without case distinctions. For $\Gamma = \gamma^0$, $\gamma^3\gamma_5$ and $\gamma^0\gamma_\perp^\rho\gamma_5$, and for the gluon operator considered in Ref.~\cite{Yao:2022vtp}, we reproduce the results of that reference. In the forward limit we agree with Ref.~\cite{Monahan:2026skv} and confirm the finite difference with the coordinate-space kernels of Refs.~\cite{Balitsky:2019krf,Balitsky:2021qsr}. We have also checked that, in the forward limit, the quark kernels reproduce the known one-loop matching of the reduced pseudo-ITD (after normalization at zero Ioffe time) and of the $\ms$ quasi-PDF~\cite{Radyushkin:2018cvn,Zhang:2018ggy,Izubuchi:2018srq}. We have given the forward $\xi = 0$ limit of the matching kernels in App. \ref{app: forward}.

Lattice calculations of gluon GPDs involve linear combinations of many Lorentz indices for the matrix elements of space-like  $\m G^{\mu\nu\alpha\beta}$ operators. The kernels presented here allow one to match any such combination and to select projections that are least affected by higher-twist contamination, in particular by the kinematic twist-three contributions~\cite{Braun:2023alc} that appear for open transverse indices in off-forward kinematics. Together with the Lorentz-covariant decomposition of Ref.~\cite{Schoenleber:2024auy}, they provide the perturbative input for extracting the gluon GPDs of spin-0 and spin-$1/2$ hadrons from lattice QCD at next-to-leading order. Natural next steps are the conversion of our matching kernels to ratio-type and hybrid renormalization schemes~\cite{Orginos:2017kos,Ji:2020brr}, the inclusion of kinematic higher-twist corrections, and the extension to two loops.

\acknowledgments
J.S. was supported by the Excellence Cluster ORIGINS funded by the Deutsche Forschungsgemeinschaft under Grant No.~EXC - 2094 - 390783311.
Y.J. is grateful for the support from the National Natural Science Foundation of China under Grant No.12535006 and No.12647103, from the Guangdong Basic and Applied Basic Research Foundation under Grant No. 2026A1515011306, and from the University Development Fund of the Chinese University of Hong Kong, Shenzhen, under the Grant No. UDF01003869.
R.S.S. is supported by the NSF CAREER Award Number (FAIN): 2541836 and the Laboratory Directed Research and Development (LDRD No. $23-051$) of BNL and RIKEN-BNL
Research Center.
Claude and ChatGPT were used extensively in the later stages of the work. In particular, they have been used for performing checks, debugging the FORM and Mathematica code and transcribing the Mathematica results into LaTeX.

\appendix

\begin{center}
    {\large\bfseries APPENDIX}
\end{center}
\vspace{1em}

\section{Renormalization kernels of the light-ray operators} \label{app: Zs}
In the following we present the one-loop renormalization kernels defined in eq. \eqref{eq: lightray renorm}. These serve as a non-trivial check of the IR divergent contributions to the position space matching kernels $C$. The full singlet renormalization kernels are known at two loops \cite{Braun:2019qtp}.
\begin{align} \notag
Z_{QQ}^V(\alpha,\beta;\mu)
&= \delta(\alpha)\delta(\beta)
+ \frac{\alpha_s(\mu) C_F}{4\pi\epsilon}
\bigg\{{
2\delta(\beta)\left[\frac{1-\alpha}{\alpha}\right]_+
+ 2\delta(\alpha)\left[\frac{1-\beta}{\beta}\right]_+
+ 2-\delta(\alpha)\delta(\beta)
\bigg\}},
\\ \notag
Z_{QG}^V(\alpha,\beta;\mu)
&= -\frac{\alpha_s(\mu)}{4\pi\epsilon}\,
4T_F n_f
\left\{(1-\alpha)(1-\beta)+3\alpha\beta\right\},
\\ \notag
Z_{GQ}^V(\alpha,\beta;\mu)
&= \frac{\alpha_s(\mu)}{4\pi\epsilon}\,
2C_F\left\{\delta(\alpha)\delta(\beta)+2\right\},
\\ \notag
Z_{GG}^V(\alpha,\beta;\mu)
&= \delta(\alpha)\delta(\beta)
+ \frac{\alpha_s(\mu)}{4\pi\epsilon}
\Bigg\{
2C_A\delta(\beta)\left[\frac{(1-\alpha)^2}{\alpha}\right]_+
+ 2C_A\delta(\alpha)\left[\frac{(1-\beta)^2}{\beta}\right]_+
\\ \notag
&\hspace{35mm}
+ 8C_A\left[(1-\alpha)(1-\beta)+2\alpha\beta\right]
+ (\beta_0-6C_A)\delta(\alpha)\delta(\beta)
\Bigg\},
\\ \notag
Z_{QQ}^A(\alpha,\beta;\mu)
&= \delta(\alpha)\delta(\beta)
+ \frac{\alpha_s(\mu) C_F}{4\pi\epsilon}
\bigg\{{
2\delta(\beta)\left[\frac{1-\alpha}{\alpha}\right]_+
+ 2\delta(\alpha)\left[\frac{1-\beta}{\beta}\right]_+
+ 2-\delta(\alpha)\delta(\beta)
\bigg\}},
\\ \notag
Z_{QG}^A(\alpha,\beta;\mu)
&= \frac{\alpha_s(\mu)}{4\pi\epsilon}\,
4T_F n_f(1-\alpha-\beta),
\\ \notag
Z_{GQ}^A(\alpha,\beta;\mu)
&= -\frac{\alpha_s(\mu)}{4\pi\epsilon}\,
2C_F\left\{\delta(\alpha)\delta(\beta)-2\right\},
\\ \notag
Z_{GG}^A(\alpha,\beta;\mu)
&= \delta(\alpha)\delta(\beta)
+ \frac{\alpha_s(\mu)}{4\pi\epsilon}
\Bigg\{
2C_A\delta(\beta)\left[\frac{(1-\alpha)^2}{\alpha}\right]_+
+ 2C_A\delta(\alpha)\left[\frac{(1-\beta)^2}{\beta}\right]_+
\\ \notag
&\hspace{35mm}
+ 8C_A(1-\alpha-\beta)
+ (\beta_0-6C_A)\delta(\alpha)\delta(\beta)
\Bigg\},
\\ \notag
Z_{QQ}^T(\alpha,\beta;\mu)
&= \delta(\alpha)\delta(\beta)
+ \frac{\alpha_s(\mu) C_F}{4\pi\epsilon}
\bigg\{{
2\delta(\beta)\left[\frac{1-\alpha}{\alpha}\right]_+
+ 2\delta(\alpha)\left[\frac{1-\beta}{\beta}\right]_+
-\delta(\alpha)\delta(\beta)
\bigg\}},
\\ \notag
Z_{QG}^T(\alpha,\beta;\mu)
&= 0,
\\ \notag
Z_{GQ}^T(\alpha,\beta;\mu)
&= 0,
\\ \notag
Z_{GG}^T(\alpha,\beta;\mu)
&= \delta(\alpha)\delta(\beta)
+ \frac{\alpha_s(\mu)}{4\pi\epsilon}
\Bigg\{
2C_A\delta(\beta)\left[\frac{(1-\alpha)^2}{\alpha}\right]_+
+ 2C_A\delta(\alpha)\left[\frac{(1-\beta)^2}{\beta}\right]_+
\\ 
&\hspace{35mm}
+ (\beta_0-6C_A)\delta(\alpha)\delta(\beta)
\Bigg\}.
\end{align}

\section{Forward matching kernels} \label{app: forward}

In this appendix we give the pseudo- and quasi-GPD matching kernels of sections~\ref{sec: pseudo} and \ref{sec: quasi} at $\xi = 0$. This covers the forward limit $t = 0$, in which the GPDs reduce to parton distributions, as well as purely transverse momentum transfer $t = -\Delta_\perp^2$, which is the kinematics of impact-parameter distributions. In the strictly forward case $p' = p$ the matrix elements are understood with the vacuum expectation value of the operator subtracted, so that the contribution of the unit operator is absent. This is explained in Appendix~\ref{app: unit}.

At $\xi = 0$ the argument $\chi(\alpha,\beta) = (1-\alpha-\beta)\,y$ depends on $\alpha$ and $\beta$ only through $w = 1-\alpha-\beta$, so that only the projections
\begin{align} \label{eq: c(w)}
c(w;L) = \int_0^1 d\alpha \int_0^{\bar\alpha} d\beta\, C(\alpha,\beta;L)\,\delta(1-\alpha-\beta-w), \qquad 0 \leq w \leq 1,
\end{align}
of the position-space kernels enter, e.g.\ $P_{QQ}(x,y;0,L) = \int_0^1 dw\, c_{QQ}(w;L)\,\delta(x-wy)$. Consequently, $P_{QQ}$ and $P_{GG}$ are of the form $|y|^{-1}f(x/y)$, $P_{QG}$ is of the form $(y|y|)^{-1}f(x/y)$ and $P_{GQ}$ is of the form ${\rm sgn}(y)\,f(x/y)$. The quasi-GPD kernels have the same form, with $f$ depending in addition on $\ln(2|y|\,v\cdot P/\mu)$. Both edges $\alpha = 0$ and $\beta = 0$ of the integration domain are mapped onto the interval between $0$ and $y$, so that the kernels depend on the longitudinal indices only through $\delta^{a3}+\delta^{b3}$ and $\delta^{ab}$ and are symmetric under $a\leftrightarrow b$.

For $x \neq 0$ the expressions below are the limits $\xi\to0$ of those in sections~\ref{sec: pseudo} and \ref{sec: quasi}, in which the apparent singularities at $\xi = 0$ cancel. In addition, $P_{QG}^{V,a}$ and $W_{QG}^{V,a}$ contain the endpoint terms of eqs.~\eqref{eq: PQG endpoint} and \eqref{eq: WQG endpoint} at $x = 0$. As in the main text, $\theta\big(x(y-x)\big)$ restricts $x$ to lie between $0$ and $y$, $\theta\big(x(x-y)\big)$ restricts it to lie outside this interval, and $[\ldots]_0$ denotes the prescription of eq.~\eqref{eq: plus x0} with $x_0 = 0$, i.e.\ the plus prescription in $x/y$, $\int dy\, [K(x,y)]_0\, F(y) = \int dy\, K(x,y)\big[F(y) - (x/y)\,F(x)\big]$. The distribution $\mathcal D$ is defined in eq.~\eqref{eq: D action}. For $a = 0$ the quark-in-quark kernels reproduce the known one-loop matching of the reduced pseudo-ITD (after normalization at zero Ioffe time)~\cite{Radyushkin:2018cvn} and of the $\ms$ quasi-PDF~\cite{Izubuchi:2018srq}.

\subsection{Pseudo-space}

The quark-in-quark kernel reads
\begin{align} \notag
P_{QQ}^{X,a}(x,y;0,L) &= \delta(x-y) + \frac{\alpha_s C_F}{2\pi}\Bigg\{ \bigg[\theta\big(x(y-x)\big)\bigg(\frac{2(L-1)\,|x|}{|y|\,|x-y|}
\\ \notag
&\hspace{30mm} - \frac{4}{|x-y|}\ln\frac{|x-y|}{|y|}\bigg)\bigg]_0 + \big(2-2L\big)\delta(x-y)
\\ \label{eq: PQQ fwd}
&\hspace{20mm} + \begin{cases} \big(L+1+2\delta^{a3}\big)\,\theta\big(x(y-x)\big)\,\dfrac{|x-y|}{y^2}, & X=V,A,\\[3mm] 0, & X=T. \end{cases}\Bigg\}
\end{align}
The quark-in-gluon kernels read
\begin{align} \notag
P_{QG}^{V,a}(x,y;0,L) &= \frac{\alpha_s T_F}{2\pi}\bigg\{ \theta\big(x(y-x)\big)\,\frac{L\big(x^2+(x-y)^2\big) + 2\delta^{a3}(x-y)^2}{y^3\,|y|}
\\ \notag
&\hspace{20mm} - \frac{2\big(L+\delta^{a3}\big)}{3y}\,\delta(x)\bigg\},
\\ \label{eq: PQG fwd}
P_{QG}^{A,a}(x,y;0,L) &= \frac{\alpha_s T_F}{2\pi}\, L\,\theta\big(x(y-x)\big)\,\frac{y-2x}{y^2\,|y|},
\end{align}
and $P_{QG}^{T,a} = 0$. For the flavor-singlet combinations these are multiplied by $n_f$. The term proportional to $\delta(x)$ is the endpoint term of eq.~\eqref{eq: PQG endpoint}. It is unrelated to the vacuum contribution discussed in Appendix~\ref{app: unit}. It belongs to the coefficient function of the twist-two gluon operator and multiplies the hadronic quantity $\int dy\, \f F_G^V(y)/y$, whereas the unit operator contributes independently of the hadron state. In the convolution with $\f F_G^V$, which is even in $y$, it vanishes when the $y$-integral is understood as a principal value. The same holds for the endpoint term of $W_{QG}^{V,a}$ in eq.~\eqref{eq: WQG fwd}. The gluon-in-gluon kernel reads
\begin{align} \notag
P_{GG}^{X,ab}(x,y;0,L) &= \delta(x-y) + \frac{\alpha_s C_A}{2\pi}\Bigg\{ \bigg[\theta\big(x(y-x)\big)\bigg(\frac{2L\,x^2}{y^2\,|x-y|} - \frac{4|x|}{|y|\,|x-y|}
\\ \notag
&\hspace{20mm} - \frac{4}{|x-y|}\ln\frac{|x-y|}{|y|} + \big(\delta^{a3}+\delta^{b3}\big)\Big(\frac{|x|}{|y|\,|x-y|} + \frac{|x|}{y^2}\Big)\bigg)\bigg]_0
\\ \label{eq: PGG fwd}
&\hspace{20mm} + \Big(2-2L-\frac{L}{2}\big(\delta^{a3}+\delta^{b3}\big)\Big)\delta(x-y) + \widehat P_{GG}^{X,ab}\Bigg\},
\end{align}
where
\begin{align} \notag
\widehat P_{GG}^{V,ab}(x,y;0,L) &= \theta\big(x(y-x)\big)\bigg[\frac{(4L+6)\,|x|\,|x-y|}{|y|^3} + \Big(2L + \frac{2}{3}\big(5+\delta^{ab}\big)\Big)\frac{|x-y|^3}{y^4}\bigg],
\\ \notag
\widehat P_{GG}^{A,ab}(x,y;0,L) &= (2+4L)\,\theta\big(x(y-x)\big)\,\frac{|x|\,|x-y|}{|y|^3},
\\ \notag
\widehat P_{GG}^{T,ab}(x,y;0) &= \theta\big(x(y-x)\big)\bigg[\frac{2|x|\,|x-y|}{|y|^3} + \frac{2|x-y|^3}{3y^4}
\\ \label{eq: PGGpoly fwd}
&\hspace{20mm} + \big(\delta^{a3}+\delta^{b3}\big)\Big(\frac{2(x-y)^2}{|y|^3} - \frac{2|x-y|^3}{3y^4}\Big)\bigg].
\end{align}
The gluon-in-quark kernels read
\begin{align} \notag
P_{GQ}^{V,ab}(x,y;0,L) &= -\frac{\alpha_s C_F}{\pi}\bigg\{\Big(L+\frac32+\frac{\delta^{ab}}{2}-\delta^{a3}-\delta^{b3}\Big){\rm sgn}(x)
\\ \notag
&\hspace{20mm} - {\rm sgn}(y)\,\theta\big(x(y-x)\big)\bigg[\big(L+2+\delta^{ab}\big)\frac{(x-y)^2}{y^2}
\\ \notag
&\hspace{30mm} - 2\big(\delta^{a3}+\delta^{b3}\big)\frac{|x-y|}{|y|} + L + 1\bigg]\bigg\},
\\ \notag
P_{GQ}^{A,ab}(x,y;0,L) &= -\frac{\alpha_s C_F}{\pi}\bigg\{\Big(\delta^{a3}+\delta^{b3}-\frac{\delta^{ab}}{2}\Big){\rm sgn}(x)
\\ \notag
&\hspace{20mm} - {\rm sgn}(y)\,\theta\big(x(y-x)\big)\bigg[\big(L-\delta^{ab}\big)\frac{(x-y)^2}{y^2}
\\ \label{eq: PGQ fwd}
&\hspace{30mm} + 2\big(\delta^{a3}+\delta^{b3}\big)\frac{|x-y|}{|y|} - L\bigg]\bigg\},
\end{align}
and $P_{GQ}^{T,ab} = 0$. The terms proportional to ${\rm sgn}(x)$ are the $y$-independent tails of eq.~\eqref{eq: PGQ tail}. At $\xi = 0$ they make up the full kernel for all $x$ outside the interval between $0$ and $y$, not only for $|x| > |y|$. For the components of eqs.~\eqref{eq: res 0303} and \eqref{eq: res 03ij} we obtain
\begin{align} \notag
P_{GG}^{0303}(x,y;0) &= \frac{\alpha_s C_A}{\pi}\,\theta\big(x(y-x)\big)\bigg[\frac{|x|\,|x-y|}{|y|^3} + \frac{2|x-y|^3}{3y^4}\bigg],
\\ \notag
P_{GQ}^{0303}(x,y;0) &= -\frac{\alpha_s C_F}{\pi}\bigg[\frac{{\rm sgn}(x)}{2} - {\rm sgn}(y)\,\theta\big(x(y-x)\big)\frac{(x-y)^2}{y^2}\bigg],
\\ \notag
P_{GG}^{03ij}(x,y;0) &= \frac{2\alpha_s C_A}{\pi}\,\theta\big(x(y-x)\big)\,\frac{|x|\,|x-y|}{|y|^3},
\\ \label{eq: P0303 03ij fwd}
P_{GQ}^{03ij}(x,y;0) &= -\frac{2\alpha_s C_F}{\pi}\bigg[\frac{{\rm sgn}(x)}{2} - {\rm sgn}(y)\,\theta\big(x(y-x)\big)\frac{(x-y)^2}{y^2}\bigg].
\end{align}

\subsection{Quasi-space}

We use the shorthand
\begin{align}
\ell_u = \ln\frac{2v\cdot P\,|u|}{\mu}.
\end{align}
The quark-in-quark kernel reads
\begin{align} \notag
W_{QQ}^{X,a}(x,y;0,\tilde L) &= \delta(x-y) + \frac{\alpha_s C_F}{2\pi}\Bigg\{ \bigg[2\theta\big(x(y-x)\big)\bigg(\frac{|x|\,(\ell_x+\ell_{x-y})}{|y|\,|x-y|} + \frac{1}{|y|}\bigg)
\\ \notag
&\hspace{20mm} + 2\theta\big(x(x-y)\big)\bigg(\frac{1}{|x-y|} - \frac{{\rm sgn}(x-y)\,|x|}{y\,|x-y|}\ln\frac{|x|}{|x-y|}\bigg)\bigg]_0
\\ \label{eq: WQQ fwd}
&\hspace{20mm} + 2\,\delta(x-y) - 2\,\mathcal D(x-y) + \widehat W_{QQ}^{X,a}\Bigg\},
\end{align}
where $\widehat W_{QQ}^{T,a} = 0$ and
\begin{align} \label{eq: WQQpoly fwd}
\widehat W_{QQ}^{V,a} = \widehat W_{QQ}^{A,a} = \frac{|x-y|}{y^2}\Big(\ell_{x-y} - \frac12 + \delta^{a3}\Big) - \frac{|x|}{y^2}\Big(\ell_x - \frac12 + \delta^{a3}\Big) + \frac{{\rm sgn}(x)}{y}\Big(\ell_x + \frac12 + \delta^{a3}\Big).
\end{align}
The quark-in-gluon kernels read
\begin{align} \notag
W_{QG}^{V,a}(x,y;0,\tilde L) &= -\frac{\alpha_s T_F}{2\pi}\bigg\{ \frac{{\rm sgn}(x-y)\,\ell_{x-y}}{y^2} + \frac{|x-y|}{y^4}\big(2x\,\ell_{x-y} - 3x + y\big) - \frac{{\rm sgn}(x)\,\ell_x}{y^2}
\\ \notag
&\hspace{20mm} + \frac{2|x|}{y^3}\big(\ell_x - 1\big) - \frac{x|x|}{y^4}\big(2\ell_x - 3\big) - 2\delta^{a3}\,\theta\big(x(y-x)\big)\frac{(x-y)^2}{y^3\,|y|}\bigg\}
\\ \notag
&\quad - \frac{\alpha_s T_F}{3\pi y}\,\frac{d}{dx}\bigg[{\rm sgn}(x)\Big(\ell_x + \frac{\delta^{a3}}{2}\Big)\bigg],
\\ \notag
W_{QG}^{A,a}(x,y;0,\tilde L) &= \frac{\alpha_s T_F}{2\pi}\bigg\{ \frac{{\rm sgn}(x-y)\,\ell_{x-y} + {\rm sgn}(x)\,\ell_x}{y^2} + \frac{2|x-y|}{y^3}\big(\ell_{x-y} - 1\big)
\\ \label{eq: WQG fwd}
&\hspace{20mm} - \frac{2|x|}{y^3}\big(\ell_x - 1\big)\bigg\},
\end{align}
and $W_{QG}^{T,a} = 0$. For the flavor-singlet combinations these are multiplied by $n_f$. The last term of $W_{QG}^{V,a}$ is the endpoint term of eq.~\eqref{eq: WQG endpoint}, with the derivative taken in the sense of distributions. The terms proportional to $\delta^{a3}$ carry no logarithm and coincide with those of $P_{QG}^{V,a}$ in eq.~\eqref{eq: PQG fwd}. The gluon-in-gluon kernel reads
\begin{align} \notag
W_{GG}^{X,ab}(x,y;0,\tilde L) &= \delta(x-y) + \frac{\alpha_s C_A}{2\pi}\Bigg\{ \bigg[\theta\big(x(y-x)\big)\bigg(\frac{2x^2\,(\ell_x+\ell_{x-y})}{y^2\,|x-y|} - \frac{1}{|x-y|} + \frac{6}{|y|}
\\ \notag
&\hspace{20mm} - \frac{4|x-y|}{y^2} + \big(\delta^{a3}+\delta^{b3}\big)\Big(\frac{|x|}{|y|\,|x-y|} + \frac{|x|}{y^2}\Big)\bigg)
\\ \notag
&\hspace{20mm} + \theta\big(x(x-y)\big)\bigg(\frac{3}{|x-y|} + \frac{2\,{\rm sgn}(x-y)}{y}
\\ \notag
&\hspace{30mm} - \frac{2x^2}{y^2\,|x-y|}\ln\frac{|x|}{|x-y|}\bigg)\bigg]_0
\\ \label{eq: WGG fwd}
&\hspace{20mm} + 2\,\delta(x-y) - \Big(2+\frac{\delta^{a3}+\delta^{b3}}{2}\Big)\mathcal D(x-y) + \widehat W_{GG}^{X,ab}\Bigg\},
\end{align}
where $\widehat W_{GG}^{T,ab}(x,y;0) = \widehat P_{GG}^{T,ab}(x,y;0)$ of eq.~\eqref{eq: PGGpoly fwd} and
\begin{align} \notag
\widehat W_{GG}^{V,ab}(x,y;0,\tilde L) &= \frac{|x-y|}{y^2}\big(4\ell_{x-y} - 1\big) + \frac{(x-y)|x-y|}{y^3}\big(4\ell_{x-y} - 3\big)
\\ \notag
&\quad + \frac{|x-y|^3}{y^4}\Big(2\ell_{x-y} - 2 + \frac{\delta^{ab}}{3}\Big)
\\ \notag
&\quad - \frac{|x|}{y^2}\big(2\ell_x + \delta^{ab}\big) + \frac{x|x|}{y^3}\big(2\ell_x - 1 + \delta^{ab}\big) - \frac{|x|^3}{y^4}\Big(2\ell_x - 2 + \frac{\delta^{ab}}{3}\Big)
\\ \notag
&\quad + \frac{{\rm sgn}(x)}{y}\Big(2\ell_x + \frac53 + \frac{\delta^{ab}}{3}\Big),
\\ \notag
\widehat W_{GG}^{A,ab}(x,y;0,\tilde L) &= \frac{|x-y|}{y^2}\big(4\ell_{x-y} - 3\big) + \frac{(x-y)|x-y|}{y^3}\big(4\ell_{x-y} - 5\big)
\\ \label{eq: WGGpoly fwd}
&\quad + \frac{|x|}{y^2}\big(4\ell_x - 3\big) - \frac{x|x|}{y^3}\big(4\ell_x - 5\big).
\end{align}
The gluon-in-quark kernels read
\begin{align} \notag
W_{GQ}^{V,ab}(x,y;0,\tilde L) &= -\frac{\alpha_s C_F}{\pi}\bigg\{ \frac{(x-y)|x-y|}{y^2}\Big(\ell_{x-y} - \frac12 + \frac{\delta^{ab}}{2}\Big)
\\ \notag
&\hspace{20mm} - \frac{x|x|}{y^2}\Big(\ell_x - \frac12 + \frac{\delta^{ab}}{2}\Big) + \frac{|x|}{y}\big(2\ell_x + \delta^{ab}\big)
\\ \notag
&\hspace{20mm} - \big(\delta^{a3}+\delta^{b3}\big)\frac{|x|-|x-y|}{y} + {\rm sgn}(x-y)\Big(\ell_{x-y} + \frac12\Big)\bigg\},
\\ \notag
W_{GQ}^{A,ab}(x,y;0,\tilde L) &= -\frac{\alpha_s C_F}{\pi}\bigg\{ \frac{(x-y)|x-y|}{y^2}\Big(\ell_{x-y} - \frac32 - \frac{\delta^{ab}}{2}\Big)
\\ \notag
&\hspace{20mm} - \frac{x|x|}{y^2}\Big(\ell_x - \frac32 - \frac{\delta^{ab}}{2}\Big) + \frac{|x|}{y}\big(2\ell_x - 2 - \delta^{ab}\big)
\\ \label{eq: WGQ fwd}
&\hspace{20mm} + \big(\delta^{a3}+\delta^{b3}\big)\frac{|x|-|x-y|}{y} - {\rm sgn}(x-y)\,\ell_{x-y}\bigg\},
\end{align}
and $W_{GQ}^{T,ab} = 0$. Since the kernels of eqs.~\eqref{eq: res 0303} and \eqref{eq: res 03ij} contain no logarithms, the corresponding quasi-GPD kernels at $\xi = 0$ coincide with the pseudo-GPD kernels of eq.~\eqref{eq: P0303 03ij fwd}.

\subsection{Contribution of the unit operator} \label{app: unit}

The OPE of the space-like operators contains the unit operator $\unit$, see eq.~\eqref{eq: OPE}, which we have dropped in the factorization theorems of section~\ref{sec: review}. In this appendix we give its coefficient function and explain how it contributes to forward matrix elements. We denote by $c_{\unit,Q}^{\mu}(z_{12})$ and $c_{\unit,G}^{\mu \nu \alpha \beta}(z_{12})$ the coefficients of $\unit$ in the OPE of the quark operator $\m Q^{(\gamma^{\mu})}(z_1,z_2)$ of a single flavor and of the gluon operator $\m G^{\mu \nu \alpha \beta}(z_1,z_2)$, respectively. They are the vacuum expectation values of these operators in perturbation theory, and at tree level they read
\begin{align} \notag
c_{\unit,Q}^{\mu}(z_{12}) &= \frac{2 i N_c}{\pi^2}\, \frac{z_{12}^{\mu}}{(z_{12}^2)^2},
\\ \notag
c_{\unit,G}^{\mu \nu \alpha \beta}(z_{12}) &= \frac{N_c^2-1}{\pi^2 (z_{12}^2)^2} \bigg [ g^{\mu \alpha} g^{\nu \beta} - g^{\mu \beta} g^{\nu \alpha}
\\ \label{eq: unit coefficient}
&\quad - \frac{2}{z_{12}^2} \Big ( z_{12}^{\mu} z_{12}^{\alpha} g^{\nu \beta} - z_{12}^{\mu} z_{12}^{\beta} g^{\nu \alpha} - z_{12}^{\nu} z_{12}^{\alpha} g^{\mu \beta} + z_{12}^{\nu} z_{12}^{\beta} g^{\mu \alpha} \Big ) \bigg ].
\end{align}
To all orders the coefficient functions are restricted by Lorentz covariance, parity and charge conjugation, since they can only be built from $z_{12}^{\mu}$ and $g^{\mu \nu}$. For the quark operators this leaves $\Gamma = \gamma^{\mu}$ with $c_{\unit,Q}^{\mu} \propto z_{12}^{\mu}$, which is odd under $z_1 \leftrightarrow z_2$. In the frame of eq.~\eqref{eq: frame} the unit operator therefore appears only in the charge-conjugation-even part $\m Q^{(\gamma^3)}(z_1,z_2) - \m Q^{(\gamma^3)}(z_2,z_1)$ of the vector operator, and not for $\Gamma = \gamma^0$ or in the axial-vector and transversity operators. For the gluon operator only the two tensor structures in eq.~\eqref{eq: unit coefficient} are available. They contribute to $g_{\perp ij} \m G^{aibj}$ with $a = b$, to $\m G^{0303}$ and to $\m G^{ijij}$, but not to the projections with $i\epsilon_{\perp ij}$ and $\tau_{\perp ij}^{\rho \sigma}$, nor to $\m G^{03ij}$.

The matrix element of the unit operator between momentum eigenstates is the normalization of the states,
\begin{align} \label{eq: unit ME}
\bra{p'} \unit \ket{p} = \braket{p' | p} = 2p^0 (2\pi)^3 \delta^{(3)}(\vec p\,' - \vec p\,).
\end{align}
It vanishes for $p' \neq p$, which is the reason why the unit operator does not appear in eq.~\eqref{eq: factorization 2} and in the factorization formulas eqs.~\eqref{eq: quasi fact} and \eqref{eq: pseudo fact} for GPDs. In the forward case $p' = p$ it does not vanish. The unsubtracted Ioffe-time distributions in eqs.~\eqref{eq: frak IQ} and \eqref{eq: frak IG} then receive the additional terms
\begin{align} \label{eq: unit ITD}
\frak I_Q^{(\gamma^{\mu})} \supset \frac{\braket{p | p}}{2 v \cdot P}\, c_{\unit,Q}^{\mu}(-uv;\mu), \qquad \frak I_G^{\mu \nu \alpha \beta} \supset - \frac{\braket{p | p}}{(v \cdot P)^2}\, c_{\unit,G}^{\mu \nu \alpha \beta}(-uv;\mu).
\end{align}
At fixed $u$, the vacuum coefficient functions are independent of the Ioffe time $\omega$. For either coefficient function, denoted here by $c_{\unit}$ with indices suppressed, we therefore have
\begin{align} \label{eq: unit pseudo}
\int_{-\infty}^{\infty}\frac{d\omega}{2\pi}\, e^{ix\omega}\,c_{\unit}(-uv;\mu) = c_{\unit}(-uv;\mu)\,\delta(x).
\end{align}
This zero mode refers to the vacuum coefficient function alone. In eq.~\eqref{eq: unit ITD}, the normalization factors depend on $\omega$ through $v\cdot P=\omega/u$ at fixed $u$. Hence eq.~\eqref{eq: unit pseudo} does not imply a pure $\delta(x)$ contribution to the normalized pseudo-distributions. The disconnected contribution is proportional to the volume of space through $\braket{p | p}$ and has the power-like short-distance singularity $u^{-3}$ for the quark and $u^{-4}$ for the gluon operator. For the quasi-distributions the Fourier transform is taken with respect to $u$ at fixed $v \cdot P$, so that the contribution is nonlocal in $x$. With eq.~\eqref{eq: unit coefficient} it is proportional to $(x\, v \cdot P)^2\, {\rm sgn}(x)$ for the quark and to $|x\, v \cdot P|^3$ for the gluon operator, which grows with $|x|$ instead of being confined to the physical region.

The terms in eq.~\eqref{eq: unit ITD} are not part of the parton distributions. They are the disconnected contribution $\braket{p | p} \bra{0} \m O \ket{0}$ to the forward matrix element of the space-like operator $\m O = \m Q^{(\gamma^3)}, \m G^{\mu \nu \alpha \beta}$, and they are removed by defining the forward matrix elements with the vacuum expectation value subtracted before normalization and Fourier transformation,
\begin{align} \label{eq: vacuum subtraction}
\bra{p} \m O \ket{p} \to \bra{p} \m O \ket{p} - \braket{p | p} \bra{0} \m O \ket{0}.
\end{align}
This is the vacuum subtraction that is required in lattice calculations of forward gluon and flavor-singlet quark matrix elements. It removes the unit operator to all orders in $\alpha_s$, together with the vacuum condensates of the scalar higher-twist operators, and it leaves the twist-two contributions unchanged, since the vacuum expectation values of the twist-two operators vanish by Lorentz invariance. The matching kernels are therefore the same in forward and off-forward kinematics, provided the forward matrix elements are understood in the sense of eq.~\eqref{eq: vacuum subtraction}. Equivalently, the forward limit of the off-forward matrix elements, to which the unit operator does not contribute, is free of the disconnected contribution in eq.~\eqref{eq: unit ITD}. We adopt this convention for the forward kernels given above.

\bibliographystyle{JHEP}
\bibliography{bibl}

\end{document}